\documentclass[12pt]{article}

\usepackage[margin=1in]{geometry}

\usepackage{natbib}

\usepackage{url}

\usepackage{xcolor}

\definecolor{simblue}{HTML}{1F5FA8}
\definecolor{simorange}{HTML}{D0662B}
\definecolor{simmagenta}{HTML}{A23B72}
\definecolor{custom}{HTML}{0A8754}
\colorlet{wone}{simblue}
\colorlet{wtwo}{simorange}
\colorlet{wthree}{simmagenta}
\colorlet{regcolor}{black!65}

\usepackage{tikz}

\usepackage{pgfplots}

\pgfplotsset{compat=1.18}

\pgfplotsset{
  paperbase/.style={
    axis lines*=left,axis line style={gray!60},
    tick style={gray!60},major tick length=2pt,minor tick length=1.2pt,
    ymajorgrids,grid style={gray!15},
    tick label style={font=\scriptsize},label style={font=\footnotesize},
    title style={font=\small,yshift=-2pt},
    scaled y ticks=false,
    every axis plot/.append style={line width=1.1pt},
    error bars/error bar style={line width=0.6pt,opacity=0.7},
    error bars/error mark options={rotate=90,mark size=1.5pt,line width=0.6pt},
  },
  simaxis/.style={
    paperbase,
    width=0.5\textwidth,height=6cm,
    xmin=3300,xmax=78000,
    xtick={4000,8000,16000,32000,64000},
    xticklabels={4k,8k,16k,32k,64k},
    xlabel={Sample size $n$},
  },
  effectaxis/.style={
    paperbase,
    ylabel={Estimated effect},
  },
  placeboaxis/.style={
    effectaxis,
    width=0.7\textwidth,height=6cm,
    xmin=0.45,xmax=6.55,xtick={1,2,...,6},
    xticklabels={2018Q4,2019Q1,2019Q2,2019Q3,2019Q4,2020Q1},
    xlabel={Placebo treatment date},
    ymin=-0.012,ymax=0.012,ytick={-0.012,-0.006,0,0.006,0.012},
    yticklabels={$-0.012$,$-0.006$,$0$,$0.006$,$0.012$},
  },
  esaxis/.style={
    effectaxis,
    width=\textwidth,height=6.5cm,
    xmin=0.3,xmax=16.7,
    xtick={1,5,9,13},xticklabels={2018Q1,2019Q1,2020Q1,2021Q1},
    minor xtick={1,2,...,16},
    xlabel={Quarter of assignment},
    ymin=-0.03,ymax=0.09,
    ytick={-0.02,0,0.02,0.04,0.06,0.08},
    yticklabels={$-0.02$,$0$,$0.02$,$0.04$,$0.06$,$0.08$},
  },
  mrline/.style={simblue,mark=*,mark size=1.8pt},
  sxline/.style={simorange,mark=square*,mark size=1.6pt},
  regline/.style={regcolor,mark=triangle*,mark size=2.1pt},
  orline/.style={gray!80,densely dashed,mark=none,line width=0.9pt},
}
\newcommand{\legmr}{\tikz[baseline=-0.6ex]{\draw[simblue,line width=1.1pt](0,0)--(0.5,0);\fill[simblue](0.25,0)circle(1.8pt);}}
\newcommand{\legsx}{\tikz[baseline=-0.6ex]{\draw[simorange,line width=1.1pt](0,0)--(0.5,0);\fill[simorange](0.19,-0.06)rectangle(0.31,0.06);}}
\newcommand{\legreg}{\tikz[baseline=-0.6ex]{\draw[regcolor,line width=1.1pt](0,0)--(0.5,0);\fill[regcolor](0.17,-0.065)--(0.33,-0.065)--(0.25,0.085)--cycle;}}
\newcommand{\legor}{\tikz[baseline=-0.6ex]{\draw[gray!80,densely dashed,line width=0.9pt](0,0)--(0.5,0);}}
\newcommand{\legmrpt}{\tikz[baseline=-0.6ex]{\fill[simblue](0,0)circle(1.8pt);}}
\newcommand{\legsxpt}{\tikz[baseline=-0.6ex]{\fill[simorange](-0.06,-0.06)rectangle(0.06,0.06);}}
\newcommand{\legregpt}{\tikz[baseline=-0.6ex]{\fill[regcolor](-0.08,-0.065)--(0.08,-0.065)--(0,0.085)--cycle;}}

\usepackage{graphicx}

\usepackage{amsmath}

\usepackage{booktabs}
\usepackage{threeparttable}

\usepackage{amssymb}

\usepackage{setspace}

\newcommand{\floatnote}[1]{%
  \par\vspace{0.5em}%
  \begin{minipage}{0.9\linewidth}
    \setstretch{1}%
    \footnotesize
    \textit{Notes:} #1\par
  \end{minipage}\par
}

\usepackage{amsthm}

\usepackage{enumitem}

\usepackage[nopatch=footnote]{microtype}

\usepackage{placeins}

\usepackage{float}

\usepackage{needspace}

\usepackage[colorlinks=true,linkcolor=custom,citecolor=custom,urlcolor=custom]{hyperref}

\title{Any-One Robust Treatment Effect Estimation with Higher-Order Neyman Orthogonality\footnote{I am particularly grateful to Whitney Newey for his guidance throughout this project. I also thank seminar participants from the MIT Econometrics Lunch for helpful feedback. I used Claude and ChatGPT to assist with the preparation of this manuscript. This work was supported by the Paul E. Gray (1954) Undergraduate Research Opportunities Program Fund.}}

\author{Rivka Lipkovitz\footnote{Department of Economics, Massachusetts Institute of Technology. Email: \href{mailto:rivkal@mit.edu}{rivkal@mit.edu}.}}

\date{\today}

\newtheorem{theorem}{Theorem}

\newtheorem{assumption}{Assumption}

\newtheorem{lemma}{Lemma}

\begin{document}

\maketitle

\begin{abstract}
  There are many empirical settings where a unit is treated only when $C$ conditions are satisfied, such as difference-in-differences ($C=2$) and triple-difference ($C=3$) designs. Researchers typically estimate the average treatment effect on the treated (ATT) using linear regressions, which can be biased if the functional form is misspecified. I develop a semiparametric estimation framework for these settings that combines an outcome regression with $C$ condition-specific density-ratio weights, each analogous to an inverse propensity weight. This framework nests many common estimators, including double/debiased machine learning and difference-in-differences estimators. Under appropriate restrictions on the outcome model and density ratios, the resulting estimator is any-one robust, meaning it is consistent if any one of the $C+1$ nuisance functions is correctly specified. Moreover, its score is Neyman orthogonal of order $C$, which allows for root-$n$ inference if the product of the $C+1$ nuisance estimation errors shrinks faster than $1/\sqrt{n}$. In a simulation with slowly converging random forests, the estimator achieves near-nominal coverage, while a first-order Neyman orthogonal estimator does not. In an application to the USPTO's 2020 switch to automated examiner assignment, I estimate an increase in examiner specialization approximately 40\% smaller than the difference-in-differences estimate.
  \end{abstract}

\newpage

\section{Introduction}\label{sec:intro}
In many settings, a unit is treated only when several conditions are satisfied. The most common example is difference-in-differences for repeated cross-sections, where a unit is treated only if it is treatment-eligible and is observed in the post-treatment period. There are then four groups, one for each combination of the two conditions: the treatment-ineligible units in the pre-treatment period, the treatment-ineligible units in the post-treatment period, the treatment-eligible units in the pre-treatment period, and the treatment-eligible units in the post-treatment period (the treated group). More generally, if there are \(C\) conditions, the sample can be divided into \(2^C\) groups, of which \(2^C-1\) are untreated and one is treated. For example, under 18 U.S.C.\ \S~3553(f), a judge sentencing a defendant convicted of certain drug offenses must disregard the mandatory minimum sentence if the defendant satisfies five conditions.\footnote{The defendant must (1) not have more than four criminal history points (excluding one-point offenses), a prior three-point offense, or a prior two-point violent offense; (2) not have used violence or credible threats of violence, or possessed a firearm or other dangerous weapon, in connection with the offense; (3) not have committed an offense that resulted in death or serious bodily injury; (4) not have been an organizer, leader, manager, or supervisor of others in the offense, or engaged in a continuing criminal enterprise; and (5) have truthfully provided the government all information and evidence about the offense by the time of sentencing.} Difference-in-differences corresponds to the case with two conditions, and triple differences corresponds to the case with three. 

In applied work, the average treatment effect on the treated (ATT) in these settings is usually estimated with a difference-in-differences or triple-difference regression, controlling for confounders linearly. With two conditions, this regression is
\[
Y_i=\beta_0+\beta_1D_{1i}+\beta_2D_{2i}+\beta_3D_{1i}D_{2i}+\beta_4'X_i+\varepsilon_i,
\]
where \(D_{1i}\) and \(D_{2i}\) indicate the two conditions, \(X_i\) is a vector of covariates, and \(\beta_3\) is the estimate of the ATT. Controlling for the covariates can account for differences between the groups. However, if the covariates do not affect the outcome in the parametric form the researcher chose, the regression can still be biased.

Several papers have proposed ways to estimate the ATT semiparametrically. \citet{abadie2005semiparametric} demonstrated that instead of controlling for covariates linearly, one can use the propensity score to reweight control units to match the covariate distribution of treated units. Later work by \citet{sant2020doubly} combined inverse probability weighting with outcome regression in a manner analogous to augmented inverse probability weighting to construct three estimators, one for panel data and two for repeated cross-sections. Their estimators are doubly robust, meaning that they are consistent if either the propensity score or the outcome regression for the control group is correctly specified.

Building on the work of \citet{chernozhukov2018double}, \citet{chang2020double}, \citet{akbari2025semiparametric}, and \citet{sant2026difference} constructed scores for difference-in-differences and triple-difference estimators that are Neyman orthogonal, allowing for root-$n$ inference when the product of the errors in the outcome regression and the propensity score is $o_p(n^{-1/2})$. Therefore, it is sufficient for both errors to converge faster than $n^{-1/4}$, meaning that machine learning methods can be used to estimate the nuisance functions even more flexibly.  Researchers have also begun to consider higher-order Neyman orthogonality, which allows for the nuisance functions to converge even more slowly than $n^{-1/4}$ \citep{mackey2018orthogonal, bonhomme2026higher, bonhomme2026neyman, chetverikov2026triple}.

In this paper, I propose a framework for estimating the ATT in settings with any number of conditions. This framework combines one outcome regression with $C$ density-ratio weights, each analogous to the inverse propensity weight for a condition being satisfied. The resulting estimator is any-one robust: it is consistent if any one of the $C+1$ nuisance functions is consistently estimated. Additionally, the score is Neyman orthogonal of order $C$, so it is possible to achieve root-$n$ inference if the product of the errors in the $C+1$ nuisance functions is $o_p(n^{-1/2})$. Therefore, if all of the functions converge at the same rate, each only needs to converge faster than $n^{-1/(2C+2)}$. For example, if $C=2$, each function only needs to converge faster than $n^{-1/6}$. This can be useful when the machine-learning estimators of the nuisance functions converge slowly, for example because there are many covariates relative to the sample size.

To obtain these properties, I impose two key restrictions. First, although I allow the effects of covariates on the outcome to be modeled nonparametrically, I require the covariate adjustment function to be common across all groups. Specifically, units with the same covariates must have the same expected untreated outcome, up to additive condition-specific fixed effects. I refer to this restriction as the \emph{constant conditional parallel trends assumption}, as it strengthens the conditional parallel trends assumption of \citet{abadie2005semiparametric} by requiring these fixed effects not to vary with the covariates. Second, I impose the \emph{weight invariance} assumption, which requires that the density ratio associated with changing one condition be the same, up to scale, whatever the values of the other conditions. That is, each condition changes the relative frequency of different covariate values in the same way in every group. In addition to being important for any-one robustness, by reducing the number of density-ratio functions that must be estimated from \(2^C-1\) to \(C\), this restriction can slightly improve finite-sample efficiency relative to other semiparametric estimators of the ATT, and more so when $C$ is large. I further show that the weight invariance assumption is weaker than the no compositional changes assumption of \citet{sant2020doubly}.

The framework encompasses several commonly used estimators in the literature as special cases. It nests the standard difference-in-differences and triple-difference estimators when the density-ratio weights are set to one and the outcome regression is estimated parametrically. Moreover, when \(C=1\), the framework reduces to the standard setting with a treatment and control group, so each nuisance function only needs to converge faster than \(n^{-1/(2+2)}=n^{-1/4}\), which is the rate requirement of double/debiased machine learning. When $C=1$, any-one robustness is the same as double robustness, and the estimator takes a similar form to augmented inverse propensity weighting \citep{robins1994estimation,scharfstein1999adjusting}.

To the best of my knowledge, the only other estimator of treatment effects that achieves any-one robustness with respect to more than two nuisance functions is \citet{athey2026triply} with their triply robust estimator for panel data. \citet{athey2026triply} combine an outcome model estimated using the matrix completion estimator from \citet{athey2021matrix} with unit and time weights constructed analogously to synthetic control weights \citep{abadie2010synthetic}. Their estimator is consistent if any one of these three components---the outcome model, the unit weights, or the time weights---is correctly specified, and the data is generated from a factor model. My proposed estimator is similar in that it also employs weighting along multiple dimensions. However, I contribute to the literature by providing the first characterization of any-one robust estimation of the ATT under more than two conditions. Any-one robustness is also different from multiple robustness. \citet{hanwang2013} call an estimator multiply robust if it is consistent when any one of several candidate models for the propensity score or the outcome regression is correct, and \citet{molina2017} if it is consistent when any one of several particular subsets of the nuisance functions is correctly specified. Any-one robustness only requires that at least one of the nuisance functions be correctly specified. 

Formally, higher-order Neyman orthogonality requires that the population moment associated with an estimating equation have vanishing derivatives with respect to the nuisance functions, evaluated at their true values, up to a specified order. Previous work has constructed such scores by deriving these higher-order derivatives and including corresponding bias-correction terms \citep{robins2008higher, mackey2018orthogonal, shi2021deeply, bonhomme2026higher, bonhomme2026neyman, chetverikov2026triple}. Such constructions can be challenging and, in some cases, impossible, such as in a partially linear model with a Gaussian residual \citep{mackey2018orthogonal}. In contrast, my approach achieves higher-order orthogonality without requiring additional bias-correction terms. Instead, it is directly implied by the structure of the problem that the bias is proportional to the product of the nuisance estimation errors. This is a multi-factor version of the mixed bias property of \citet{rotnitzky2021mixed}.

I evaluate the proposed estimator in two settings. First, I conduct a simulation where the nuisance functions are estimated with slowly converging random forests. I find that my estimator achieves coverage close to the nominal level, whereas a slightly modified version of the Sant'Anna--Xu estimator does not. Second, I revisit the study of \citet{pairolero2026automated}, who examine whether the introduction of an automated system that assigns patent applications to examiners based on their technological expertise increased examiner specialization. I extend their analysis by using neural networks to control for 144{,}020 covariates that may confound the effect. The proposed estimator produces a treatment effect estimate approximately 40\% smaller than the original estimate and also smaller than the first-order Neyman orthogonal doubly robust estimate. Additionally, it performs much better than the regression on placebo tests with earlier treatment dates.

The rest of the paper is organized as follows. In Section~\ref{sec:setup}, I introduce the setup and the necessary assumptions. In Section~\ref{sec:mr}, I describe the score, explain connections with other estimators, and prove that it is any-one robust and higher-order Neyman orthogonal. In Section~\ref{sec:theory}, I give sufficient conditions for the estimator to be consistent and asymptotically normal. I report simulation results in Section~\ref{sec:simulations} and present the empirical application in Section~\ref{sec:application}. I conclude in Section~\ref{sec:conclusion}. The proofs are in Appendix~\ref{app:proofs}.

\section{Setup}\label{sec:setup}
\begin{figure}[t]
    \centering
    \begin{tabular}{@{}c@{\hspace{1.75cm}}c@{}}
    \begin{tikzpicture}[
        vtx/.style={circle, draw=black!75, fill=white, inner sep=0pt, minimum size=4.2pt, line width=0.6pt},
        vtxT/.style={circle, draw=custom, fill=custom, inner sep=0pt, minimum size=6pt},
        halo/.style={circle, draw=custom!35, fill=custom!12, inner sep=0pt, minimum size=12pt},
        glab/.style={font=\footnotesize, inner sep=1.5pt},
        gedge/.style={draw=black!70, line width=0.7pt},
        axlab/.style={font=\footnotesize, text=black!55, inner sep=1pt}
      ]
      \coordinate (00) at (0,0);
      \coordinate (10) at (2.4,0);
      \coordinate (01) at (0,2.4);
      \coordinate (11) at (2.4,2.4);
      \draw[gedge] (00)--(10) (10)--(11) (11)--(01) (01)--(00);
      \node[axlab] at (1.2,0.28) {\(D_1\)};
      \node[axlab] at (0.28,1.2) {\(D_2\)};
      \node[vtx] at (00) {};
      \node[vtx] at (10) {};
      \node[vtx] at (01) {};
      \node[halo] at (11) {};
      \node[vtxT] at (11) {};
      \node[glab, anchor=north] at ([yshift=-1pt]00) {\((0,0)\)};
      \node[glab, anchor=north] at ([yshift=-1pt]10) {\((1,0)\)};
      \node[glab, anchor=south] at ([yshift=1pt]01) {\((0,1)\)};
      \node[glab, anchor=south] at ([yshift=5pt]11) {\((1,1)\)};
    \end{tikzpicture}
    &
    \begin{tikzpicture}[
        vtx/.style={circle, draw=black!75, fill=white, inner sep=0pt, minimum size=4.2pt, line width=0.6pt},
        vtxT/.style={circle, draw=custom, fill=custom, inner sep=0pt, minimum size=6pt},
        halo/.style={circle, draw=custom!35, fill=custom!12, inner sep=0pt, minimum size=12pt},
        glab/.style={font=\footnotesize, inner sep=1.5pt},
        gedge/.style={draw=black!70, line width=0.7pt},
        axlab/.style={font=\footnotesize, text=black!55, inner sep=1pt}
      ]
      \coordinate (000) at (0,0);
      \coordinate (100) at (2.3,0);
      \coordinate (010) at (0,2.3);
      \coordinate (110) at (2.3,2.3);
      \coordinate (001) at (1.00,0.58);
      \coordinate (101) at (3.30,0.58);
      \coordinate (011) at (1.00,2.88);
      \coordinate (111) at (3.30,2.88);
      \draw[gedge] (000)--(100) (100)--(110) (110)--(010) (010)--(000);
      \draw[gedge] (001)--(101) (101)--(111) (111)--(011) (011)--(001);
      \draw[gedge] (000)--(001) (100)--(101) (010)--(011) (110)--(111);
      \node[vtx] at (000) {};
      \node[vtx] at (100) {};
      \node[vtx] at (010) {};
      \node[vtx] at (110) {};
      \node[vtx] at (001) {};
      \node[vtx] at (101) {};
      \node[vtx] at (011) {};
      \node[halo] at (111) {};
      \node[vtxT] at (111) {};
      \node[glab, anchor=north] at ([yshift=-1pt]000) {\((0,0,0)\)};
      \node[glab, anchor=north] at ([yshift=-1pt]100) {\((1,0,0)\)};
      \node[glab, anchor=east] at ([xshift=-2pt]010) {\((0,1,0)\)};
      \node[glab, anchor=north east] at ([xshift=-6pt, yshift=-4pt]110) {\((1,1,0)\)};
      \node[glab, anchor=south west] at ([xshift=4pt, yshift=7pt]001) {\((0,0,1)\)};
      \node[glab, anchor=west] at ([xshift=2pt]101) {\((1,0,1)\)};
      \node[glab, anchor=south] at ([yshift=1pt]011) {\((0,1,1)\)};
      \node[glab, anchor=south] at ([yshift=5pt]111) {\((1,1,1)\)};
    \end{tikzpicture}
    \\[0.55em]
    {\small (a) \(C=2\)} & {\small (b) \(C=3\)}
    \end{tabular}
    \caption{Groups created by multiple treatment conditions}
    \label{fig:groups}
    \floatnote{Each vertex represents a group \(d\in\{0,1\}^C\), and edges connect vertices that differ in exactly one condition. The highlighted vertex \(D=\mathbf 1_C\) is the treated group. Panels (a) and (b) illustrate the cases \(C=2\) and \(C=3\), respectively.}
    \end{figure}
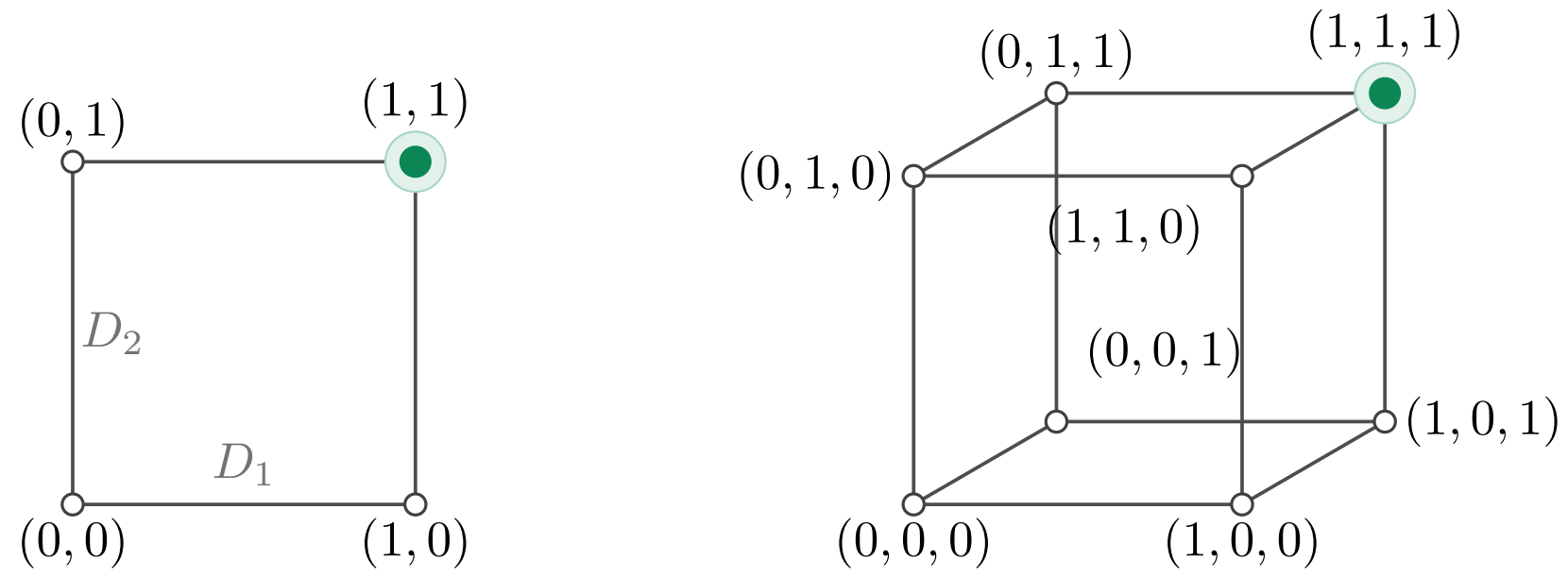

This section introduces the notation and identifying assumptions. Let the random variable $D \in\{0,1\}^C$ indicate which conditions are satisfied, where the $j$-th component of $D$ is 1 if the $j$-th condition is satisfied and 0 otherwise. For example, if a unit satisfies $D_1$ but not $D_2$, then $D = (1,0)$. Group $d$ consists of the observations where $D=d$. A unit receives treatment if and only if it satisfies all the conditions, which corresponds to $D$ being $\mathbf 1_C$, the vector of $C$ ones. Figure~\ref{fig:groups} provides a visual representation of the groups. Each group is represented by a vertex of a $C$-dimensional hypercube (a square for $C=2$ and a cube for $C=3$), and edges connect groups that differ by exactly one condition. The treated group is highlighted in green.

For each $d\in\{0,1\}^C$, let $Y_1(d)$ and $Y_0(d)$ denote the potential outcomes under treatment and control, respectively, when $D=d$, and let $X \in \mathbb{R}^{d_X}$ denote a vector of observed pre-treatment covariates. I impose the usual consistency assumption:
\begin{assumption}[Consistency]\label{ass:consistency}
    $Y=\mathbf 1\{D=\mathbf 1_C\}Y_1(\mathbf 1_C)+\sum_{d\ne\mathbf 1_C}\mathbf 1\{D=d\}Y_0(d)$.
    \end{assumption}
Thus, we only observe a potential outcome under treatment, $Y_1(\mathbf 1_C)$, for the treated group $D=\mathbf 1_C$. For every other group $d$, we observe the potential outcome under control, $Y_0(d)$, and $Y_1(d)$ is never observed.
We can now collect the variables for a single observation as $W = (Y, D', X')'$. We observe an i.i.d.\ sample $W_1,\ldots,W_n$. The parameter of interest is the ATT,
    \[
    \tau_0
    =\mathbb E[Y\mid D=\mathbf 1_C]
    -\mathbb E[Y_0(\mathbf 1_C)\mid D=\mathbf 1_C],
    \]
which I assume is finite. Because we cannot observe the potential outcome under control for treated units, the second term is not observed. To identify it, we need additional assumptions. These assumptions involve two types of nuisance functions, density-ratio weights and an outcome regression, which I introduce in the remainder of this section.

\subsection{Density-ratio weights}\label{sec:weights}

The first type of nuisance function reweights untreated units so that they resemble the treated units, in a similar way to inverse propensity weighting. Let \(e_j\) denote the \(j\)-th standard unit vector, and let \(f_{X\mid D=d}\) denote the density of \(X\) conditional on \(D=d\). Define the weight for condition \(j\) as 
$$ \alpha_0^{(j)}(x) = \frac{f_{X\mid D=\mathbf 1_C}(x)} {f_{X\mid D=\mathbf 1_C-e_j}(x)}. $$ 
The group \(\mathbf 1_C-e_j\) consists of the units that satisfy every condition except \(j\). If we reweight this group with \(\alpha_0^{(j)}(x)\), we can reproduce the covariate distribution of the treated group. To ensure the weight is well-defined, we need an overlap assumption:

\begin{assumption}[Overlap]\label{ass:overlap}
    For every \(d\in\{0,1\}^C\), \(p_0(d):=\mathbb P(D=d)>0\). For each \(j\in\{1,\ldots,C\}\), \(P_{X\mid D=\mathbf 1_C}\) is absolutely continuous with respect to \(P_{X\mid D=\mathbf 1_C-e_j}\).
    \end{assumption}

Assumption~\ref{ass:overlap} requires that units are observed in every group with positive probability. It also ensures that the above density ratios are well-defined, because every covariate value that occurs in the treated group must also occur in the group that satisfies every condition except condition \(j\). Importantly, this rules out settings where a condition is determined by a cutoff in a covariate that also affects the outcome (such as income being above a certain threshold). In such settings, the groups have no overlapping support in that covariate, so the density-ratio weights will be undefined. Fortunately, a regression discontinuity design can usually be used instead.

Next, I assume that this same density ratio, up to scale, can be used not only to compare the treated group with the group that satisfies all conditions except $j$, but to compare any pair of groups that differ only in the $j$-th condition.

\begin{assumption}[Weight invariance]\label{ass:propinv}

For each $j\in\{1,\ldots,C\}$ and each $d$ with $d_j=1$,
\[
    f_{X\mid D=d}(x)\propto\alpha_0^{(j)}(x)f_{X\mid D=d-e_j}(x).
  \]
\end{assumption}

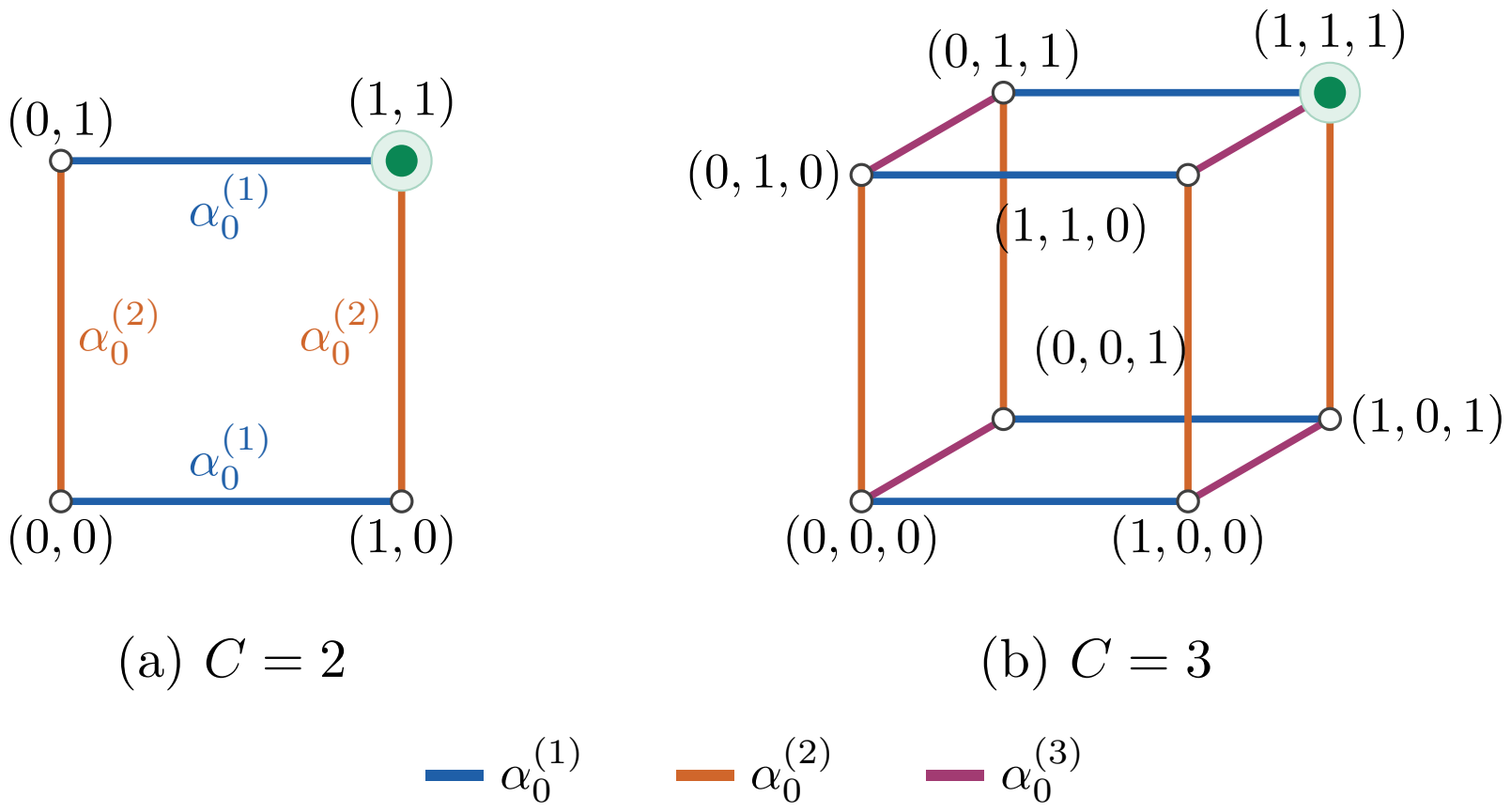
\begin{figure}[t]
\centering
\begin{tabular}{@{}c@{\hspace{1.5cm}}c@{}}
\begin{tikzpicture}[
    vtx/.style={circle, draw=black!75, fill=white, inner sep=0pt, minimum size=4.2pt, line width=0.6pt},
    vtxT/.style={circle, draw=custom, fill=custom, inner sep=0pt, minimum size=6pt},
    halo/.style={circle, draw=custom!35, fill=custom!12, inner sep=0pt, minimum size=12pt},
    glab/.style={font=\footnotesize, inner sep=1.5pt},
    wlab/.style={font=\footnotesize, inner sep=1pt},
    e1/.style={draw=wone, line width=1.45pt},
    e2/.style={draw=wtwo, line width=1.45pt}
  ]
  \coordinate (00) at (0,0);
  \coordinate (10) at (2.4,0);
  \coordinate (01) at (0,2.4);
  \coordinate (11) at (2.4,2.4);
  \draw[e1] (00)--(10) (01)--(11);
  \draw[e2] (00)--(01) (10)--(11);
  \node[wlab, text=wone] at (1.2,0.32) {\(\alpha_0^{(1)}\)};
  \node[wlab, text=wone] at (1.2,2.08) {\(\alpha_0^{(1)}\)};
  \node[wlab, text=wtwo] at (0.42,1.2) {\(\alpha_0^{(2)}\)};
  \node[wlab, text=wtwo] at (1.98,1.2) {\(\alpha_0^{(2)}\)};
  \node[vtx] at (00) {};
  \node[vtx] at (10) {};
  \node[vtx] at (01) {};
  \node[halo] at (11) {};
  \node[vtxT] at (11) {};
  \node[glab, anchor=north] at ([yshift=-1pt]00) {\((0,0)\)};
  \node[glab, anchor=north] at ([yshift=-1pt]10) {\((1,0)\)};
  \node[glab, anchor=south] at ([yshift=1pt]01) {\((0,1)\)};
  \node[glab, anchor=south] at ([yshift=5pt]11) {\((1,1)\)};
\end{tikzpicture}
&
\begin{tikzpicture}[
    vtx/.style={circle, draw=black!75, fill=white, inner sep=0pt, minimum size=4.2pt, line width=0.6pt},
    vtxT/.style={circle, draw=custom, fill=custom, inner sep=0pt, minimum size=6pt},
    halo/.style={circle, draw=custom!35, fill=custom!12, inner sep=0pt, minimum size=12pt},
    glab/.style={font=\footnotesize, inner sep=1.5pt},
    e1/.style={draw=wone, line width=1.45pt},
    e2/.style={draw=wtwo, line width=1.45pt},
    e3/.style={draw=wthree, line width=1.45pt}
  ]
  \coordinate (000) at (0,0);
  \coordinate (100) at (2.3,0);
  \coordinate (010) at (0,2.3);
  \coordinate (110) at (2.3,2.3);
  \coordinate (001) at (1.00,0.58);
  \coordinate (101) at (3.30,0.58);
  \coordinate (011) at (1.00,2.88);
  \coordinate (111) at (3.30,2.88);
  \draw[e1] (000)--(100) (001)--(101) (011)--(111);
  \draw[e2] (000)--(010) (100)--(110) (001)--(011) (101)--(111);
  \draw[e3] (000)--(001) (100)--(101) (010)--(011) (110)--(111);
  \draw[e1] (010)--(110);
  \node[vtx] at (000) {};
  \node[vtx] at (100) {};
  \node[vtx] at (010) {};
  \node[vtx] at (110) {};
  \node[vtx] at (001) {};
  \node[vtx] at (101) {};
  \node[vtx] at (011) {};
  \node[halo] at (111) {};
  \node[vtxT] at (111) {};
  \node[glab, anchor=north] at ([yshift=-1pt]000) {\((0,0,0)\)};
  \node[glab, anchor=north] at ([yshift=-1pt]100) {\((1,0,0)\)};
  \node[glab, anchor=east] at ([xshift=-2pt]010) {\((0,1,0)\)};
  \node[glab, anchor=north east] at ([xshift=-6pt, yshift=-4pt]110) {\((1,1,0)\)};
  \node[glab, anchor=south west] at ([xshift=4pt, yshift=7pt]001) {\((0,0,1)\)};
  \node[glab, anchor=west] at ([xshift=2pt]101) {\((1,0,1)\)};
  \node[glab, anchor=south] at ([yshift=1pt]011) {\((0,1,1)\)};
  \node[glab, anchor=south] at ([yshift=5pt]111) {\((1,1,1)\)};
\end{tikzpicture}
\\[0.55em]
{\small (a) \(C=2\)} & {\small (b) \(C=3\)}
\\[0.65em]
\multicolumn{2}{c}{%
  \footnotesize
  \textcolor{wone}{\rule[0.35ex]{1.15em}{2.2pt}}\ \(\alpha_0^{(1)}\)
  \hspace{1.15em}
  \textcolor{wtwo}{\rule[0.35ex]{1.15em}{2.2pt}}\ \(\alpha_0^{(2)}\)
  \hspace{1.15em}
  \textcolor{wthree}{\rule[0.35ex]{1.15em}{2.2pt}}\ \(\alpha_0^{(3)}\)
}
\end{tabular}
\caption{Density-ratio weights under weight invariance}
\label{fig:weights}
\floatnote{Each edge connects two groups that differ by exactly one condition. Edges corresponding to condition \(j\) share the same density-ratio weight \(\alpha_0^{(j)}\), up to scale, regardless of the values of the remaining conditions. The highlighted vertex \(D=\mathbf 1_C\) is the treated group. Panels (a) and (b) illustrate the cases \(C=2\) and \(C=3\), respectively.}
\end{figure}

In other words, changing condition $j$ changes the relative frequency of different covariate values in the same way, whichever group we start from. Suppose $D_1$ indicates being treatment-eligible, $D_2$ indicates being in the post-treatment period, and $X$ is income. Weight invariance requires that if, in the pre-treatment period, the ratio of units earning \$80{,}000 to units earning \$20{,}000 is five times higher among eligible units than among ineligible units, then it must also be five times higher in the post-treatment period. Importantly, this does not prevent the income distributions from being very different across groups. Figure~\ref{fig:weights} illustrates Assumption~\ref{ass:propinv} using the hypercubes introduced in Figure~\ref{fig:groups}, where each edge now represents the density ratio between the groups it connects. Since parallel edges correspond to changes in the same condition, the assumption requires them to have the same density ratio, up to scale.

Alternatively, weight invariance can be stated in terms of the propensity score. Let $D_{-j}$ be a vector that contains all of the conditions besides condition $j$. By Bayes' rule, Assumption~\ref{ass:propinv} holds if and only if, for each $j$,
\[
\log\frac{\mathbb P(D_j=1\mid X=x,D_{-j}=d_{-j})}{\mathbb P(D_j=0\mid X=x,D_{-j}=d_{-j})}=\log\alpha_0^{(j)}(x)+\kappa_j(d_{-j})
\]
for some constants $\kappa_j(d_{-j})$. In other words, the covariates predict condition $j$ in the same way whatever the values of the other conditions, which can only multiply the odds of condition $j$ by a constant. For example, in difference-in-differences, the share of treatment-eligible units can change between the pre- and post-treatment periods, but the way the covariates predict eligibility cannot.

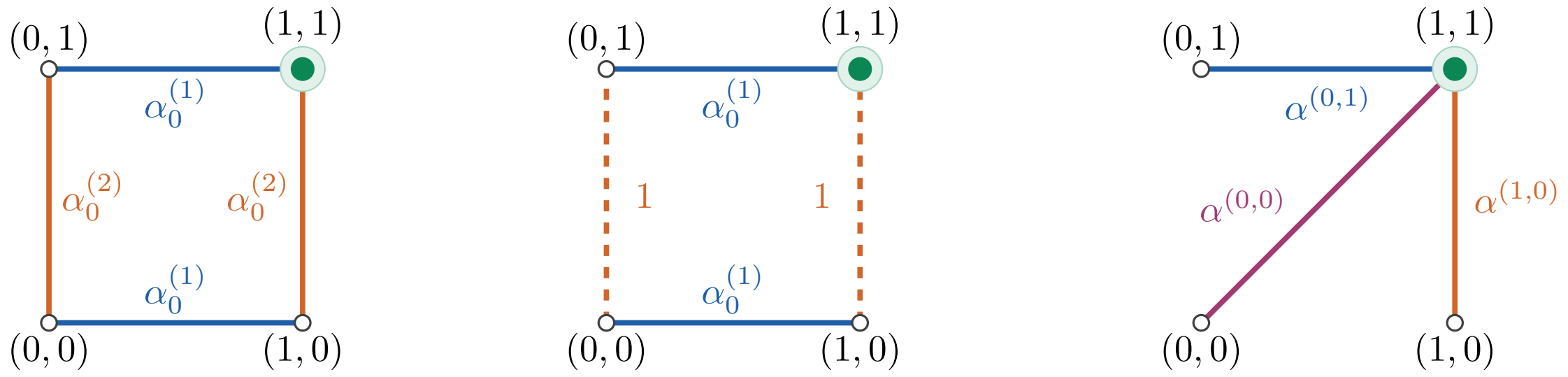
\begin{figure}[t]
    \centering
    \begin{tabular}{@{}c@{\hspace{0.8cm}}c@{\hspace{0.8cm}}c@{}}
\begin{tikzpicture}[
        vtx/.style={circle, draw=black!75, fill=white, inner sep=0pt, minimum size=4.2pt, line width=0.6pt},
        vtxT/.style={circle, draw=custom, fill=custom, inner sep=0pt, minimum size=6pt},
        halo/.style={circle, draw=custom!35, fill=custom!12, inner sep=0pt, minimum size=12pt},
        glab/.style={font=\footnotesize, inner sep=1.5pt},
        wlab/.style={font=\footnotesize, inner sep=1pt, fill=white},
        e1/.style={draw=wone, line width=1.45pt},
        e2/.style={draw=wtwo, line width=1.45pt}
      ]
      \coordinate (00) at (0,0);
      \coordinate (10) at (2.4,0);
      \coordinate (01) at (0,2.4);
      \coordinate (11) at (2.4,2.4);
      \draw[e1] (00)--(10) (01)--(11);
      \draw[e2] (00)--(01) (10)--(11);
      \node[wlab, text=wone] at (1.2,0.32) {\(\alpha_0^{(1)}\)};
      \node[wlab, text=wone] at (1.2,2.08) {\(\alpha_0^{(1)}\)};
      \node[wlab, text=wtwo] at (0.42,1.2) {\(\alpha_0^{(2)}\)};
      \node[wlab, text=wtwo] at (1.98,1.2) {\(\alpha_0^{(2)}\)};
      \node[vtx] at (00) {};
      \node[vtx] at (10) {};
      \node[vtx] at (01) {};
      \node[halo] at (11) {};
      \node[vtxT] at (11) {};
      \node[glab, anchor=north] at ([yshift=-1pt]00) {\((0,0)\)};
      \node[glab, anchor=north] at ([yshift=-1pt]10) {\((1,0)\)};
      \node[glab, anchor=south] at ([yshift=1pt]01) {\((0,1)\)};
      \node[glab, anchor=south] at ([yshift=5pt]11) {\((1,1)\)};
    \end{tikzpicture}
&
\begin{tikzpicture}[
        vtx/.style={circle, draw=black!75, fill=white, inner sep=0pt, minimum size=4.2pt, line width=0.6pt},
        vtxT/.style={circle, draw=custom, fill=custom, inner sep=0pt, minimum size=6pt},
        halo/.style={circle, draw=custom!35, fill=custom!12, inner sep=0pt, minimum size=12pt},
        glab/.style={font=\footnotesize, inner sep=1.5pt},
        wlab/.style={font=\footnotesize, inner sep=1pt, fill=white},
        e1/.style={draw=wone, line width=1.45pt},
        e2/.style={draw=wtwo, line width=1.45pt, dashed}
      ]
      \coordinate (00) at (0,0);
      \coordinate (10) at (2.4,0);
      \coordinate (01) at (0,2.4);
      \coordinate (11) at (2.4,2.4);
      \draw[e1] (00)--(10) (01)--(11);
      \draw[e2] (00)--(01) (10)--(11);
      \node[wlab, text=wone] at (1.2,0.32) {\(\alpha_0^{(1)}\)};
      \node[wlab, text=wone] at (1.2,2.08) {\(\alpha_0^{(1)}\)};
      \node[wlab, text=wtwo] at (0.36,1.2) {\(1\)};
      \node[wlab, text=wtwo] at (2.04,1.2) {\(1\)};
      \node[vtx] at (00) {};
      \node[vtx] at (10) {};
      \node[vtx] at (01) {};
      \node[halo] at (11) {};
      \node[vtxT] at (11) {};
      \node[glab, anchor=north] at ([yshift=-1pt]00) {\((0,0)\)};
      \node[glab, anchor=north] at ([yshift=-1pt]10) {\((1,0)\)};
      \node[glab, anchor=south] at ([yshift=1pt]01) {\((0,1)\)};
      \node[glab, anchor=south] at ([yshift=5pt]11) {\((1,1)\)};
    \end{tikzpicture}
&
\begin{tikzpicture}[
        vtx/.style={circle, draw=black!75, fill=white, inner sep=0pt, minimum size=4.2pt, line width=0.6pt},
        vtxT/.style={circle, draw=custom, fill=custom, inner sep=0pt, minimum size=6pt},
        halo/.style={circle, draw=custom!35, fill=custom!12, inner sep=0pt, minimum size=12pt},
        glab/.style={font=\footnotesize, inner sep=1.5pt},
        wlab/.style={font=\footnotesize, inner sep=1.5pt, fill=white},
        e1/.style={draw=wone, line width=1.45pt},
        e2/.style={draw=wtwo, line width=1.45pt},
        e3/.style={draw=wthree, line width=1.45pt}
      ]
      \coordinate (00) at (0,0);
      \coordinate (10) at (2.4,0);
      \coordinate (01) at (0,2.4);
      \coordinate (11) at (2.4,2.4);
      \draw[e1] (01)--(11);
      \draw[e2] (10)--(11);
      \draw[e3] (00)--(11);
      \node[wlab, text=wone] at (1.2,2.08) {\(\alpha^{(0,1)}\)};
      \node[wlab, text=wtwo, anchor=west] at (2.52,1.2) {\(\alpha^{(1,0)}\)};
      \node[wlab, text=wthree, anchor=south east] at (0.87,0.9) {\(\alpha^{(0,0)}\)};
      \node[vtx] at (00) {};
      \node[vtx] at (10) {};
      \node[vtx] at (01) {};
      \node[halo] at (11) {};
      \node[vtxT] at (11) {};
      \node[glab, anchor=north] at ([yshift=-1pt]00) {\((0,0)\)};
      \node[glab, anchor=north] at ([yshift=-1pt]10) {\((1,0)\)};
      \node[glab, anchor=south] at ([yshift=1pt]01) {\((0,1)\)};
      \node[glab, anchor=south] at ([yshift=5pt]11) {\((1,1)\)};
    \end{tikzpicture}
\\[0.55em]
{\small (a) Weight invariance} & {\small (b) \citet{sant2020doubly}} & {\small (c) \citet{sant2026difference}}
\end{tabular}
    \caption{Density-ratio weights for \(C=2\)}
    \label{fig:compare}
    \floatnote{\(D_1\) indicates the treatment group and \(D_2\) the post-treatment period. Each vertex is a group, and the highlighted vertex is treated. In panel (a), under weight invariance, edges that change the same condition share a density ratio up to scale, and both density ratios may differ from one. In panel (b), \citet{sant2020doubly} set the density ratio for the second condition to be equal to one (dashed edges). In panel (c), \citet{sant2026difference} use a separate density ratio from the treated group to each control group by adding a diagonal density ratio for \((0,0)\).}
    \end{figure}

While Assumption~\ref{ass:propinv} may seem strong, it is weaker than the no compositional changes assumption of \citet{sant2020doubly}. Suppose $D_1$ indicates being treatment-eligible and $D_2$ indicates being in the post-treatment period. Their assumption requires that the joint distribution of $D_1$ and $X$ be the same in both periods. That is, the proportion of eligible units and the covariate distribution within each eligibility group must remain unchanged. This implies that $\alpha_0^{(2)}(x)=1$. Assumption~\ref{ass:propinv} allows for compositional changes, provided that they change the relative frequency of covariate values in the same way for treatment-eligible and treatment-ineligible units. In a recent paper, \citet{sant2026difference} allow for unrestricted compositional changes by having a separate density-ratio weight to reweight $D=(0,0)$ to the covariate distribution of the treated group $D=(1,1)$. By contrast, Assumption~\ref{ass:propinv} requires that this additional density-ratio weight is proportional to the product of the density ratios for the two conditions, $\alpha_0^{(1)}(x)\alpha_0^{(2)}(x)$. Figure~\ref{fig:compare} visualizes the differences between Assumption~\ref{ass:propinv} and the assumptions of \citet{sant2020doubly} and \citet{sant2026difference}. Overall, Assumption~\ref{ass:propinv} is between the two in strength.

\subsection{Constant conditional parallel trends}\label{sec:outcome}

The second type of nuisance function is an outcome regression. It has two parts: a function $\mu_0$ that relates the covariates to the mean untreated outcome nonparametrically, and fixed effects for the conditions and their interactions. The assumption below states this more precisely:
\begin{assumption}[Constant conditional parallel trends]\label{ass:outcome}
There are a function $\mu_0$ and constants $\lambda_0^{(T)}$ such that, for every $x$ and $d$,
$$
\mathbb E[Y_0(d)\mid X=x,D=d]=\mu_0(x)+\sum_{\emptyset\ne  T\subsetneq\{1,\ldots,C\}}\lambda_0^{(T)}\prod_{j\in T}d_j.
$$
\end{assumption}
When $D=\mathbf 0_C$, none of the fixed effects are turned on, so $\mu_0(x)$ is the mean untreated outcome in group $\mathbf 0_C$ for a unit with covariates $x$. The $\lambda_0^{(T)}$ can be interpreted in two ways. First, $\lambda_0^{(T)}$ can be interpreted as the causal effect of turning on a condition or combination of conditions, provided that these conditions are as good as randomly assigned given the covariates. For example, if $D_1$ describes having cancer and $Y$ is the probability of death, then we would expect that making $D_1=1$ for a healthy person (who has $D_1 =0$ at baseline) would increase their probability of death, so $\lambda_0^{(1)}$ would be positive. Another possible interpretation of the  $\lambda_0^{(T)}$ is that they absorb differences in the mean untreated outcomes between different groups that cannot be explained by the covariates. Since $T$ can be any nonempty proper subset of the conditions, different combinations of conditions can have different fixed effects. However, $T$ cannot contain all of the conditions, because then the fixed effect would be indistinguishable from the treatment effect.

When $C=2$, Assumption~\ref{ass:outcome} is much more flexible than what is allowed by a standard difference-in-differences regression. Under my assumption, the outcome model can be written as
\[
\mathbb E[Y_0(d)\mid X=x,D=d]=\mu_0(x)+\lambda_0^{(1)}d_1+\lambda_0^{(2)}d_2.
\]
In comparison, the standard difference-in-differences regression requires that
\[
\mathbb E[Y_0(d)\mid X=x,D=d]=\beta_0+\beta_4'x + \lambda_0^{(1)}d_1+\lambda_0^{(2)}d_2.
\]
By replacing $\beta_0+\beta_4'x$ with $\mu_0(x)$, Assumption~\ref{ass:outcome} allows for the covariates to be adjusted for nonparametrically. However, the assumption is stronger than the conditional parallel trends assumption of \citet{abadie2005semiparametric} and \citet{sant2020doubly}, which only requires the outcome model to be written as
\[
\mathbb E[Y_0(d)\mid X=x,D=d]=\mu_0(x)+\lambda_0^{(1)}(x)d_1+\lambda_0^{(2)}(x)d_2.
\]
The reason that Assumption~\ref{ass:outcome} is called \emph{constant} conditional parallel trends is that it requires $\lambda_0^{(1)}(x)$ and $\lambda_0^{(2)}(x)$ to be constant. Suppose $D_1$ indicates being treatment-eligible and $D_2$ indicates being in the post-treatment period. Then $\lambda_0^{(2)}(x)$ is the change over time in the mean untreated outcome of units with covariates $x$, so making it constant rules out covariate-specific trends, such as untreated outcomes rising faster over time for some covariate values than for others. Similarly, $\lambda_0^{(1)}(x)$ is the difference in the mean untreated outcome between eligible and ineligible units with covariates $x$, so making it constant rules out gaps between these groups that vary with the covariates. The assumption therefore restricts the levels of the untreated outcomes as well as their trends.

\section{Any-One Robust Estimation}\label{sec:mr}

In this section, I show how to combine the density-ratio weights and the outcome regression to estimate the ATT. I first consider the cases of $C=1$ and $C=2$, which make the score and the any-one robustness property easier to understand. Then, I extend the result to any fixed number of conditions, and show how this construction is higher-order Neyman orthogonal. Finally, I explain how to estimate the nuisance functions and construct the sample estimator.

\subsection{The score with one condition}\label{sec:c1}
I start by describing the score for $C=1$ because it nests several existing estimators in the literature. In this case, $D$ is a scalar that just describes whether or not the unit is treated. Let $\mu$ and $\alpha^{(1)}$ be candidate functions for $\mu_0$ and $\alpha_0^{(1)}.$ The score is
\begin{equation}\label{eq:score-c1}
  \psi(W,\mu,\alpha,\tau)
  =\tau
  +\frac{(1-D)\{Y-\mu(X)\}\alpha^{(1)}(X)}{\mathbb E[(1-D)\alpha^{(1)}(X)]}
  -\frac{D\{Y-\mu(X)\}}{\mathbb P(D=1)}.
\end{equation}
Notice that \eqref{eq:score-c1} has the form of both the double/debiased machine learning estimator of \citet{chernozhukov2018double} and the augmented inverse propensity weighting estimator with H\'{a}jek weighting for the average treatment effect on the treated. Both of these estimators are known to be doubly robust, which corresponds to any-one robustness with two nuisance functions \citep{robins1994estimation,scharfstein1999adjusting}. The score also contains two familiar estimators as special cases. If we have $\mu(x) = 0$ for all $x$, we get H\'{a}jek-weighted inverse propensity weighting. If we instead have $\alpha^{(1)}(x) = 1$ for all $x$, we get the regression (outcome-model) estimator. 

\subsection{The score with two conditions}\label{sec:c2}
The other simple and important case is when $C=2$, because, as mentioned in Section~\ref{sec:intro}, it relates to difference-in-differences with repeated cross-sections. Recall that $D=(D_1,D_2)$ indicates which conditions are satisfied, so there are four groups, $(0,0),(0,1),(1,0)$, and $(1,1).$ Let $\mu$, $\alpha^{(1)},$ and $\alpha^{(2)}$ be candidate functions for $\mu_0$, $\alpha_0^{(1)},$ and $\alpha_0^{(2)}.$ The score is
\begin{equation}\label{eq:score-c2}
\begin{aligned}
\psi(W,\mu,\alpha,\tau)
&=\tau
-\frac{\mathbf 1\{D=(0,0)\}\{Y-\mu(X)\}\alpha^{(1)}(X)\alpha^{(2)}(X)}{\mathbb E[\mathbf 1\{D=(0,0)\}\alpha^{(1)}(X)\alpha^{(2)}(X)]}\\
&\quad+\frac{\mathbf 1\{D=(1,0)\}\{Y-\mu(X)\}\alpha^{(2)}(X)}{\mathbb E[\mathbf 1\{D=(1,0)\}\alpha^{(2)}(X)]}\\
&\quad+\frac{\mathbf 1\{D=(0,1)\}\{Y-\mu(X)\}\alpha^{(1)}(X)}{\mathbb E[\mathbf 1\{D=(0,1)\}\alpha^{(1)}(X)]}\\
&\quad-\frac{\mathbf 1\{D=(1,1)\}\{Y-\mu(X)\}}{\mathbb E[\mathbf 1\{D=(1,1)\}]}.
\end{aligned}
\end{equation}
This score can be viewed as a combination of the augmented inverse propensity weighting estimator with H\'{a}jek weighting and the difference-in-differences estimator.  There are two features that make the score like augmented inverse propensity weighting. First, to ensure that the covariate distribution is comparable across all terms, each untreated group is reweighted by the density ratios corresponding to the conditions it lacks. Second, the score uses the residual of the outcome after adjusting for the covariates, rather than the outcome itself. The fixed effects are omitted, however, because they cancel out in expectation, regardless of whether or not they are correctly specified. To see this, let $\lambda^{(1)}$ and $\lambda^{(2)}$ be arbitrary constants, and replace $\mu(X)$ with $\mu(X)+\lambda^{(1)}d_1+\lambda^{(2)}d_2$ in the term for group $d$. Then the expected score is
{\allowdisplaybreaks\begin{align*}
&\tau-\frac{\mathbb E[\mathbf 1\{D=(0,0)\}\{Y-\mu(X)\}\alpha^{(1)}(X)\alpha^{(2)}(X)]}{\mathbb E[\mathbf 1\{D=(0,0)\}\alpha^{(1)}(X)\alpha^{(2)}(X)]}\\
  &\qquad+\frac{\mathbb E[\mathbf 1\{D=(1,0)\}\{Y-\mu(X)-\lambda^{(1)}\}\alpha^{(2)}(X)]}{\mathbb E[\mathbf 1\{D=(1,0)\}\alpha^{(2)}(X)]}\\
  &\qquad+\frac{\mathbb E[\mathbf 1\{D=(0,1)\}\{Y-\mu(X)-\lambda^{(2)}\}\alpha^{(1)}(X)]}{\mathbb E[\mathbf 1\{D=(0,1)\}\alpha^{(1)}(X)]}\\
  &\qquad-\frac{\mathbb E[\mathbf 1\{D=(1,1)\}\{Y-\mu(X)-\lambda^{(1)}-\lambda^{(2)}\}]}{\mathbb E[\mathbf 1\{D=(1,1)\}]}\\
  ={}&\tau-\frac{\mathbb E[\mathbf 1\{D=(0,0)\}\{Y-\mu(X)\}\alpha^{(1)}(X)\alpha^{(2)}(X)]}{\mathbb E[\mathbf 1\{D=(0,0)\}\alpha^{(1)}(X)\alpha^{(2)}(X)]}\\
  &\qquad+\frac{\mathbb E[\mathbf 1\{D=(1,0)\}\{Y-\mu(X)\}\alpha^{(2)}(X)]}{\mathbb E[\mathbf 1\{D=(1,0)\}\alpha^{(2)}(X)]}-\lambda^{(1)}\\
  &\qquad+\frac{\mathbb E[\mathbf 1\{D=(0,1)\}\{Y-\mu(X)\}\alpha^{(1)}(X)]}{\mathbb E[\mathbf 1\{D=(0,1)\}\alpha^{(1)}(X)]}-\lambda^{(2)}\\
  &\qquad-\frac{\mathbb E[\mathbf 1\{D=(1,1)\}\{Y-\mu(X)\}]}{\mathbb E[\mathbf 1\{D=(1,1)\}]}+\lambda^{(1)}+\lambda^{(2)}\\
  ={}&\mathbb E[\psi(W,\mu,\alpha,\tau)].
\end{align*}}

To see how the estimator is similar to difference-in-differences, first note that the $(1,1)$ and $(0,0)$ groups have the same sign, which is opposite to the sign on the $(1,0)$ and $(0,1)$ groups.
Moreover, if $\alpha^{(1)}(x) = \alpha^{(2)}(x) = 1$ for all $x$, and the outcome model is fit by the OLS regression
\[
Y=\beta_0+\beta_1D_1+\beta_2D_2+\beta_3D_1D_2+\beta_4'X+\varepsilon,
\]
then solving the sample version of the score gives the difference-in-differences estimate $\hat\beta_3$. To see this, let $\mu(X)=\hat\beta_0+\hat\beta_4'X$ and add the fixed effects $\lambda^{(1)}=\hat\beta_1$ and $\lambda^{(2)}=\hat\beta_2$. Letting $\mathbb E_n$ denote the sample average, we have
{\small\begin{align*}
  0={}&\tau
  -\frac{\mathbb E_n[\mathbf 1\{D=(0,0)\}\{Y-\hat\beta_0-\hat\beta_4' X\}]}{\mathbb E_n[\mathbf 1\{D=(0,0)\}]}+\frac{\mathbb E_n[\mathbf 1\{D=(1,0)\}\{Y-\hat\beta_0-\hat\beta_1-\hat\beta_4' X\}]}{\mathbb E_n[\mathbf 1\{D=(1,0)\}]}\\
  &\; +\frac{\mathbb E_n[\mathbf 1\{D=(0,1)\}\{Y-\hat\beta_0-\hat\beta_2-\hat\beta_4' X\}]}{\mathbb E_n[\mathbf 1\{D=(0,1)\}]}-\frac{\mathbb E_n[\mathbf 1\{D=(1,1)\}\{Y-\hat\beta_0-\hat\beta_1-\hat\beta_2-\hat\beta_4'X\}]}{\mathbb E_n[\mathbf 1\{D=(1,1)\}]}.
\end{align*}}
Since the residuals in the first three terms average to zero in their respective groups and the residual in the last term averages to $\hat\beta_3$ in group $(1,1)$, we obtain $\hat\tau=\hat\beta_3$.

The score in \eqref{eq:score-c2} is also related to some of the newer estimators in the literature. When all of the nuisance functions are correct (i.e., $\mu=\mu_0$, $\alpha^{(1)}=\alpha_0^{(1)}$, and $\alpha^{(2)}=\alpha_0^{(2)}$), and Assumptions~\ref{ass:propinv} and~\ref{ass:outcome} hold, the score is equivalent to the one used by \citet{sant2026difference}, though they use a separate nuisance function in place of $\alpha_0^{(1)}(X)\alpha_0^{(2)}(X)$. Furthermore, if $\mu(X) = 0$ and $\alpha^{(2)}(X)=1$, which corresponds to no compositional changes, then the estimator is the inverse propensity weighting estimator of \citet{abadie2005semiparametric}, except that it normalizes the weights within each group.

Now I will show that this score is any-one robust, which corresponds to triple robustness in the sense of \citet{athey2026triply}. This means that $\mathbb E[\psi(W,\mu,\alpha,\tau_0)]=0$ if $\mu=\mu_0$, $\alpha^{(1)}=\alpha_0^{(1)}$, or $\alpha^{(2)}=\alpha_0^{(2)}$. I will prove this with two cases.

\paragraph{Case 1: the outcome regression is correct.} Suppose $\mu=\mu_0$. By Assumptions~\ref{ass:consistency} and~\ref{ass:outcome}, $\mathbb E[Y-\mu_0(X)\mid X,D=d]=\lambda_0^{(1)}d_1+\lambda_0^{(2)}d_2$ for $d\neq(1,1)$, and $\mathbb E[Y-\mu_0(X)\mid D=(1,1)]=\tau_0+\lambda_0^{(1)}+\lambda_0^{(2)}$. Then
{\allowdisplaybreaks\begin{align*}
\mathbb E[\psi(W,\mu_0,\alpha,\tau_0)]
={}&\tau_0-\frac{\mathbb E[\mathbf 1\{D=(0,0)\}\{Y-\mu_0(X)\}\alpha^{(1)}(X)\alpha^{(2)}(X)]}{\mathbb E[\mathbf 1\{D=(0,0)\}\alpha^{(1)}(X)\alpha^{(2)}(X)]}\\
&\qquad+\frac{\mathbb E[\mathbf 1\{D=(1,0)\}\{Y-\mu_0(X)\}\alpha^{(2)}(X)]}{\mathbb E[\mathbf 1\{D=(1,0)\}\alpha^{(2)}(X)]}\\
&\qquad+\frac{\mathbb E[\mathbf 1\{D=(0,1)\}\{Y-\mu_0(X)\}\alpha^{(1)}(X)]}{\mathbb E[\mathbf 1\{D=(0,1)\}\alpha^{(1)}(X)]}\\
&\qquad-\frac{\mathbb E[\mathbf 1\{D=(1,1)\}\{Y-\mu_0(X)\}]}{\mathbb E[\mathbf 1\{D=(1,1)\}]}\\
={}&\tau_0-\frac{\mathbb E\big[\mathbf 1\{D=(0,0)\}\,\mathbb E[Y-\mu_0(X)\mid X,D]\,\alpha^{(1)}(X)\alpha^{(2)}(X)\big]}{\mathbb E[\mathbf 1\{D=(0,0)\}\alpha^{(1)}(X)\alpha^{(2)}(X)]}\\
&\qquad+\frac{\mathbb E\big[\mathbf 1\{D=(1,0)\}\,\mathbb E[Y-\mu_0(X)\mid X,D]\,\alpha^{(2)}(X)\big]}{\mathbb E[\mathbf 1\{D=(1,0)\}\alpha^{(2)}(X)]}\\
&\qquad+\frac{\mathbb E\big[\mathbf 1\{D=(0,1)\}\,\mathbb E[Y-\mu_0(X)\mid X,D]\,\alpha^{(1)}(X)\big]}{\mathbb E[\mathbf 1\{D=(0,1)\}\alpha^{(1)}(X)]}\\
&\qquad-\mathbb E[Y-\mu_0(X)\mid D=(1,1)]\\
={}&\tau_0-\frac{\mathbb E[\mathbf 1\{D=(0,0)\}\cdot 0\cdot\alpha^{(1)}(X)\alpha^{(2)}(X)]}{\mathbb E[\mathbf 1\{D=(0,0)\}\alpha^{(1)}(X)\alpha^{(2)}(X)]}\\
&\qquad+\frac{\mathbb E[\mathbf 1\{D=(1,0)\}\lambda_0^{(1)}\alpha^{(2)}(X)]}{\mathbb E[\mathbf 1\{D=(1,0)\}\alpha^{(2)}(X)]}\\
&\qquad+\frac{\mathbb E[\mathbf 1\{D=(0,1)\}\lambda_0^{(2)}\alpha^{(1)}(X)]}{\mathbb E[\mathbf 1\{D=(0,1)\}\alpha^{(1)}(X)]}\\
&\qquad-\big(\tau_0+\lambda_0^{(1)}+\lambda_0^{(2)}\big)\\
={}&\tau_0-0+\lambda_0^{(1)}+\lambda_0^{(2)}-\big(\tau_0+\lambda_0^{(1)}+\lambda_0^{(2)}\big)=0.
\end{align*}}

\paragraph{Case 2: one of the weights is correct.} Expand out $Y-\mu(X)=\{Y-\mu_0(X)\}+\{\mu_0(X)-\mu(X)\}$. Since the denominators do not depend on the outcome regression, we can split the expected score into two parts. The part with $Y-\mu_0(X)$ and $\tau_0$ is $\mathbb E[\psi(W,\mu_0,\alpha,\tau_0)]$, which is zero for any weights by Case 1. In the remaining part, dividing the numerator and denominator of each term by $\mathbb P(D=d)$ turns it into a ratio of conditional expectations given $D=d$. Thus,
\begin{equation*}
\begin{aligned}
\mathbb E[\psi(W,\mu,\alpha,\tau_0)]
={}&-\frac{\mathbb E\big[\{\mu_0(X)-\mu(X)\}\alpha^{(1)}(X)\alpha^{(2)}(X)\mid D=(0,0)\big]}{\mathbb E\big[\alpha^{(1)}(X)\alpha^{(2)}(X)\mid D=(0,0)\big]}\\
&+\frac{\mathbb E\big[\{\mu_0(X)-\mu(X)\}\alpha^{(2)}(X)\mid D=(1,0)\big]}{\mathbb E\big[\alpha^{(2)}(X)\mid D=(1,0)\big]}\\
&+\frac{\mathbb E\big[\{\mu_0(X)-\mu(X)\}\alpha^{(1)}(X)\mid D=(0,1)\big]}{\mathbb E\big[\alpha^{(1)}(X)\mid D=(0,1)\big]}\\
&-\mathbb E\big[\mu_0(X)-\mu(X)\mid D=(1,1)\big].
\end{aligned}
\end{equation*}
By weight invariance (Assumption~\ref{ass:propinv}), we can use the true weights to make all of the expectations over the same group. In particular,
\begin{align*}
  \mathbb{E}\left[h(X) \mid D=(1,0)\right]
  &= \frac{\mathbb{E}\left[h(X)\alpha_0^{(1)}(X) \mid D=(0,0)\right]}{\mathbb{E}\left[\alpha_0^{(1)}(X) \mid D=(0,0)\right]}, \\
  \mathbb{E}\left[h(X) \mid D=(0,1)\right]
  &= \frac{\mathbb{E}\left[h(X)\alpha_0^{(2)}(X) \mid D=(0,0)\right]}{\mathbb{E}\left[\alpha_0^{(2)}(X) \mid D=(0,0)\right]}, \\
  \mathbb{E}\left[h(X) \mid D=(1,1)\right]
  &= \frac{\mathbb{E}\left[h(X)\alpha_0^{(1)}(X)\alpha_0^{(2)}(X) \mid D=(0,0)\right]}{\mathbb{E}\left[\alpha_0^{(1)}(X)\alpha_0^{(2)}(X) \mid D=(0,0)\right]}.
\end{align*}
Applying this identity to each numerator and denominator, we obtain
\begin{equation*}
\begin{aligned}
\mathbb E[\psi(W,\mu,\alpha,\tau_0)]
={}&-\frac{\mathbb E\big[\{\mu_0(X)-\mu(X)\}\alpha^{(1)}(X)\alpha^{(2)}(X)\mid D=(0,0)\big]}{\mathbb E\big[\alpha^{(1)}(X)\alpha^{(2)}(X)\mid D=(0,0)\big]}&&\text{(term 1)}\\
&+\frac{\mathbb E\big[\{\mu_0(X)-\mu(X)\}\alpha_0^{(1)}(X)\alpha^{(2)}(X)\mid D=(0,0)\big]}{\mathbb E\big[\alpha_0^{(1)}(X)\alpha^{(2)}(X)\mid D=(0,0)\big]}&&\text{(term 2)}\\
&+\frac{\mathbb E\big[\{\mu_0(X)-\mu(X)\}\alpha^{(1)}(X)\alpha_0^{(2)}(X)\mid D=(0,0)\big]}{\mathbb E\big[\alpha^{(1)}(X)\alpha_0^{(2)}(X)\mid D=(0,0)\big]}&&\text{(term 3)}\\
&-\frac{\mathbb E\big[\{\mu_0(X)-\mu(X)\}\alpha_0^{(1)}(X)\alpha_0^{(2)}(X)\mid D=(0,0)\big]}{\mathbb E\big[\alpha_0^{(1)}(X)\alpha_0^{(2)}(X)\mid D=(0,0)\big]}&&\text{(term 4)}.
\end{aligned}
\end{equation*}
If $\alpha^{(1)}=\alpha_0^{(1)}$, term 1 cancels term 2 and term 3 cancels term 4, since they are equal and have opposite signs, so the expected score is zero. Similarly, if $\alpha^{(2)}=\alpha_0^{(2)}$, term 1 cancels term 3 and term 2 cancels term 4, so again the expected score is zero.

This shows that, when $C=2$, the expected score is zero if any one of the three nuisance functions is correct.

\subsection{The general case}\label{sec:general}
I now extend the score to any fixed number of conditions. The score has the same structure as when $C=2$, but with one term for each of the $2^C$ groups. To describe these groups, for $S\subseteq\{1,\ldots,C\}$, let $d^S$ denote the group where the conditions in $S$ are satisfied and the conditions in $\{1,\ldots,C\}\setminus S$ are not. For example, when $C=3$, $d^{\{1,3\}}=(1,0,1)$ is the group that satisfies the first and third conditions, but not the second. The treated group is $d^{\{1,\ldots,C\}}=\mathbf 1_C$, and the group that does not satisfy any of the conditions is $d^{\emptyset}=\mathbf 0_C$. Let $\mu$ and $\alpha=(\alpha^{(1)},\ldots,\alpha^{(C)})$ be candidate functions for $\mu_0$ and $\alpha_0^{(1)},\ldots,\alpha_0^{(C)}$. The score is
\begin{equation}\label{eq:score}
\psi(W,\mu,\alpha,\tau) := \tau - \sum_{S\subseteq\{1,\ldots,C\}}(-1)^{|S|+C} \frac{\mathbf 1\{D=d^S\}\{Y-\mu(X)\}\prod_{j\notin S}\alpha^{(j)}(X)}{\mathbb E\left[\mathbf 1\{D=d^S\}\prod_{j\notin S}\alpha^{(j)}(X)\right]},
\end{equation}
where $j\notin S$ means $j\in\{1,\ldots,C\}\setminus S$. Notice that this reduces to \eqref{eq:score-c1} when $C=1$ and to \eqref{eq:score-c2} when $C=2$. As in the case with two conditions, each group is given the weights for the conditions it does not satisfy, so that it resembles the treated group. Each denominator is the expected weight in group $d^S$, so each term is a weighted average of $Y-\mu(X)$ within the group. The sign of each term depends on how many conditions the group satisfies, so groups that differ in exactly one condition, which are connected by an edge in Figure~\ref{fig:groups}, have opposite signs. For example, when $C=3$, the treated group and the groups that satisfy exactly one condition have the same sign, which is opposite to the sign on the groups that satisfy exactly two conditions and on group $\mathbf 0_C$. This is analogous to the triple-difference estimator. Also, rescaling any one weight multiplies the numerator and denominator of each term that contains it by the same constant, so the score does not depend on the scale of the weights.

By a similar argument to the case with two conditions, this score is also any-one robust, meaning that its expectation is zero as long as one nuisance function is correct. To state the moment conditions, for a function $h$ and $s\in[1,\infty)$, let $\|h\|_s=(\mathbb E[|h(W)|^s])^{1/s}$, and let $\|h\|_\infty$ be the essential supremum of $|h(W)|$. For functions of the covariates, the expectation is over the distribution of $X$.

\begin{assumption}[Moments]\label{ass:moments}
There exist $q,q_1,\ldots,q_C\in[2,\infty]$ such that $1/q+\sum_{j=1}^C1/q_j=1/2$, where $1/\infty:=0$, and $\|Y\|_q<\infty$.
\end{assumption}

\begin{theorem}[Any-one robustness]\label{thm:robustness}
Suppose Assumptions~\ref{ass:consistency}--\ref{ass:moments} hold, that $\|\mu\|_q$ and every $\|\alpha^{(j)}\|_{q_j}$ are finite, and that the denominators in \eqref{eq:score} are positive. Then $\mathbb E[\psi(W,\mu,\alpha,\tau_0)]=0$ if either $\mu=\mu_0$ or $\alpha^{(j)}\propto\alpha_0^{(j)}$ for at least one $j\in\{1,\ldots,C\}$.
\end{theorem}
The score is also Neyman orthogonal of order $C$, meaning that all of the derivatives of its expectation with respect to the nuisance parameters, up to and including order \(C\), vanish at the true parameter values. To see this, move each nuisance function away from the truth in a direction such that the conditions of Theorem~\ref{thm:robustness} hold in a neighborhood of the truth:
\[
\mu_t=\mu_0+t_0h_0,
\qquad
\alpha_t^{(j)}=\alpha_0^{(j)}+t_jh_j,
\qquad
F(t)=\mathbb E\left[\psi(W,\mu_t,\alpha_t,\tau_0)\right].
\]
By Theorem~\ref{thm:robustness}, $F(t)=0$ whenever $t_k=0$ for some $k$, because then one of the nuisance functions is correct. Since $F$ is smooth near zero, Hadamard's lemma implies that
\[
F(t)=t_0t_1\cdots t_C\,H(t)
\]
for a smooth function $H$. A derivative of order $C$ or less cannot eliminate all $C+1$ factors, so it is zero when $t=0$.

An interesting fact to note is that this estimator can also be used in a one-sided noncompliance setting, where only units offered treatment can take it up, but not all units that are offered the treatment necessarily take it. If $D=\mathbf 1_C$ indicates an offer, then $\tau_0$ is the intention-to-treat effect among those offered treatment. Under the usual instrumental variables assumptions, dividing $\tau_0$ by the take-up rate in the $\mathbf 1_C$ group gives the local average treatment effect for compliers \citep{bloom1984accounting}.

\subsection{Estimation}\label{sec:estimation}
I now describe how to estimate the ATT. This is done by plugging in estimates of the outcome regression and the $C$ weights into the score. It is important to use cross-fitting to avoid overfitting. This can be done by randomly partitioning the sample, independently of the observations, into $L\geq2$ folds $I_1,\ldots,I_L$, where $n_\ell=|I_\ell|$ and $n_\ell/n\to1/L$, and for each fold $\ell$, estimating the nuisance functions using only the observations outside of $I_\ell$.

First, I estimate $\mu_0$. Since the observed outcome of an untreated unit is its untreated potential outcome $Y_0(D)$, I fit $\hat\mu$ by regressing the outcome on the covariates and the fixed effects from Assumption~\ref{ass:outcome}, using only the untreated observations:
\begin{equation*}
\hat\mu_\ell\in\arg\min_{\mu\in\Gamma}\,\min_{\lambda\in\mathbb R^{2^C-2}}
\frac{\sum_{i\notin I_\ell}\mathbf 1\{D_i\ne\mathbf 1_C\}
\Big\{Y_i-\mu(X_i)-\sum_{\emptyset\ne T\subsetneq\{1,\ldots,C\}}\lambda^{(T)}\prod_{j\in T}D_{ij}\Big\}^2}
{\sum_{i\notin I_\ell}\mathbf 1\{D_i\ne\mathbf 1_C\}},
\end{equation*}
where $D_{ij}$ is the $j$-th entry of $D_i$, $\lambda$ collects the $2^C-2$ fixed effects $\lambda^{(T)}$, and $\Gamma$ is a class of candidate functions for $\mu_0$. It is important to include the fixed effects in the regression, because otherwise $\hat\mu_\ell$ would absorb the differences in mean outcomes between the groups. However, it is not necessary to retain the estimates of these fixed effects because they cancel out by similar argument as in Section \ref{sec:c2}.

Next, I estimate the weights. By weight invariance, the density ratio between every pair of groups that differ only in condition $j$ is proportional to $\alpha_0^{(j)}$. Therefore, rather than estimating a separate density ratio for each of these $2^{C-1}$ pairs, I pool all of them to estimate a single weight, which makes the estimate more precise. By Section~\ref{sec:weights}, one way to do this is to fit a classifier for $D_j$ on the observations outside $I_\ell$ in which the other conditions are included additively,
\[
\log\frac{\mathbb P(D_j=1\mid X=x,D_{-j}=d_{-j})}{\mathbb P(D_j=0\mid X=x,D_{-j}=d_{-j})}=g(x)+\kappa(d_{-j}),
\]
and set
\[
\hat\alpha_\ell^{(j)}(x)=\exp\{\hat g(x)\}.
\]
This estimates a multiple of $\alpha_0^{(j)}$, which is sufficient because the score does not depend on the scale of the weights. It is not always necessary to estimate the nuisance functions as described above though, as any estimator of $\mu_0$ or the weights can also be used, so long as they satisfy the conditions in Section~\ref{sec:theory}.

Finally, I plug these estimates into the score. In each fold, I replace the expectations in the denominators of \eqref{eq:score} with averages over $I_\ell$ and solve for $\tau$. After averaging these solutions across folds, we obtain the following estimator:
\begin{equation}\label{eq:estimator}
\hat\tau
=\sum_{\ell=1}^L\frac{n_\ell}{n}\sum_{S\subseteq\{1,\ldots,C\}}(-1)^{|S|+C}
\frac{\sum_{i\in I_\ell}\mathbf 1\{D_i=d^S\}\{Y_i-\hat\mu_\ell(X_i)\}\prod_{j\notin S}\hat\alpha_\ell^{(j)}(X_i)}
{\sum_{i\in I_\ell}\mathbf 1\{D_i=d^S\}\prod_{j\notin S}\hat\alpha_\ell^{(j)}(X_i)}.
\end{equation}
The variance of $\sqrt n(\hat\tau-\tau_0)$ is estimated by
\begin{equation}\label{eq:variance-estimator}
\begin{aligned}
\hat\sigma^2=\sum_{\ell=1}^L\frac{n_\ell}{n}\sum_{S\subseteq\{1,\ldots,C\}}
&\frac{n_\ell}{\left\{\sum_{i\in I_\ell}\mathbf 1\{D_i=d^S\}\prod_{j\notin S}\hat\alpha_\ell^{(j)}(X_i)\right\}^2}\sum_{i\in I_\ell}\mathbf 1\{D_i=d^S\}\prod_{j\notin S}\hat\alpha_\ell^{(j)}(X_i)^2\\
&\times\left\{Y_i-\hat\mu_\ell(X_i)-\frac{\sum_{k\in I_\ell}\mathbf 1\{D_k=d^S\}\{Y_k-\hat\mu_\ell(X_k)\}\prod_{j\notin S}\hat\alpha_\ell^{(j)}(X_k)}{\sum_{k\in I_\ell}\mathbf 1\{D_k=d^S\}\prod_{j\notin S}\hat\alpha_\ell^{(j)}(X_k)}\right\}^2.
\end{aligned}
\end{equation}

\section{Asymptotic Theory}\label{sec:theory}

In this section, I show that the estimator is consistent if at least one nuisance estimator converges to the truth, even if the others converge to the wrong limits. Then I show that it is asymptotically normal if, in addition, the product of the nuisance estimation errors is $o_p(n^{-1/2})$. When the functions are estimated, the norms and expectations are taken over a new observation, holding the training sample fixed. The number of conditions $C$ and the number of folds $L$ are fixed.

\subsection{Consistency}

Let $\mu_\star$ and $\alpha_\star=(\alpha_\star^{(1)},\ldots,\alpha_\star^{(C)})$ denote the probability limits of the nuisance estimators. As in Theorem~\ref{thm:robustness}, at least one of these limits has to be correct.

\begin{assumption}[Correctness]\label{ass:correct}
Either $\mu_\star=\mu_0$, or $\alpha_\star^{(j)}\propto \alpha_0^{(j)}$ for at least one $j\in\{1,\ldots,C\}$, almost surely under $P_X$.
\end{assumption}
The estimators also must converge to these limits and satisfy some additional regularity conditions.

\Needspace{12\baselineskip}
\begin{assumption}[Nuisance limits and moments]\label{ass:firststage}
For the exponents in Assumption~\ref{ass:moments}, as $n\to\infty$:
\begin{enumerate}[label=(\roman*)]
\item $\|\mu_\star\|_q<\infty$ and $\max_{1\leq\ell\leq L}\|\hat\mu_\ell-\mu_\star\|_q=o_p(1)$;
\item for every $j\in\{1,\ldots,C\}$, $\|\alpha_\star^{(j)}\|_{q_j}<\infty$ and $\max_{1\leq\ell\leq L}\|\hat\alpha_\ell^{(j)}-\alpha_\star^{(j)}\|_{q_j}=o_p(1)$;
\item for every $S\subseteq\{1,\ldots,C\}$,
\begin{equation}\label{eq:positive-normalizers}
\mathbb E\left[\mathbf 1\{D=d^S\}
\prod_{j\notin S}\alpha_\star^{(j)}(X)\right]>0.
\end{equation}
\end{enumerate}
\end{assumption}
Using these assumptions, we can prove consistency.
\begin{theorem}[Consistency]\label{thm:consistency}
Suppose Assumptions~\ref{ass:consistency}--\ref{ass:firststage} hold. Then $\hat\tau\xrightarrow{p}\tau_0$.
\end{theorem}
This effectively means that the any-one robustness property of the score carries over to the estimator. For example, when $C=2$, one weight and the outcome regression can converge to the wrong limits, as long as the other weight converges to the true weight.

\subsection{Asymptotic normality and inference}

For root-$n$ inference, I impose the following sufficient condition on the product of the nuisance estimation errors.

\begin{assumption}[Nuisance rates]\label{ass:biasrate}
For the exponents in Assumption~\ref{ass:moments}, $\|\alpha_0^{(j)}\|_{q_j/2}<\infty$ for every $j\in\{1,\ldots,C\}$. Also, for every fold $\ell$,
\begin{equation}\label{eq:productrate}
\|\hat\mu_\ell-\mu_0\|_{q/2}
\prod_{j=1}^C
\|\hat\alpha_\ell^{(j)}-\alpha_0^{(j)}\|_{q_j/2}
=o_p(n^{-1/2}).
\end{equation}
\end{assumption}

When $C=1$ and $q=q_1=4$, \eqref{eq:productrate} is the usual double/debiased machine learning condition that the product of the $L^2$ errors is $o_p(n^{-1/2})$. Since only the product of the errors is restricted, faster convergence of one nuisance function can make up for slower convergence of another. If all $C+1$ nuisance functions converge at the same rate, each only needs to converge faster than $n^{-1/(2C+2)}$. For example, with two conditions, each only needs to converge faster than $n^{-1/6}$. However, if a nuisance estimator converges to the wrong limit, its estimation error does not vanish, so the product of the remaining nuisance functions that do converge to the correct limit must be $o_p(n^{-1/2})$ to satisfy \eqref{eq:productrate}.

The asymptotic variance $\sigma^2$ is the population version of $\hat\sigma^2$ in \eqref{eq:variance-estimator}, with the fitted functions replaced by their limits $\mu_\star$ and $\alpha_\star$ and the averages replaced by expectations.

\begin{theorem}[Asymptotic normality]\label{thm:asymp}
Suppose the conditions of Theorem~\ref{thm:consistency} and Assumption~\ref{ass:biasrate} hold. Then
\begin{equation*}
\sqrt n(\hat\tau-\tau_0)\xrightarrow{d}N(0,\sigma^2),
\qquad
\hat\sigma\xrightarrow{p}\sigma.
\end{equation*}
If $\sigma^2>0$, then $\sqrt n(\hat\tau-\tau_0)/\hat\sigma\xrightarrow{d}N(0,1)$.
\end{theorem}

This means we can construct asymptotically $1-\delta$ confidence intervals with $\hat\tau\pm z_{1-\delta/2}\hat\sigma/\sqrt n$.
\section{Simulation}\label{sec:simulations}
In this section, I use a simulation to show why higher-order Neyman orthogonality matters in practice. I compare my estimator with a modified version of the doubly robust estimator of \citet{sant2026difference}, whose score is Neyman orthogonal only of order one. Aside from not being higher-order Neyman orthogonal, their default estimator differs from mine in a few other ways. Since it assumes neither constant conditional parallel trends nor weight invariance, it uses a separate outcome regression and weight for each of the three untreated groups, whereas my estimator pools observations across groups. This could improve my estimator's performance relative to the Sant'Anna--Xu estimator by increasing the sample size used to estimate each function. Therefore, to isolate the role of higher-order orthogonality, I modify the Sant'Anna--Xu estimator in two ways. First, I replace its three separate outcome regressions with $\hat\mu$. Second, I replace its weights for groups $(0,1)$ and $(1,0)$ with $\hat\alpha^{(1)}$ and $\hat\alpha^{(2)}$, respectively. Both of these changes are valid because constant conditional parallel trends and weight invariance hold in the simulation. The modified estimator is then identical to mine, except that it estimates the weight for group $(0,0)$ directly instead of using the product $\hat\alpha^{(1)}\hat\alpha^{(2)}$.

The simulation has $C=2$ conditions and 36 i.i.d.\ covariates $X_1,\ldots,X_{36}$, each uniform on $[-\sqrt3,\sqrt3]$. The first six covariates are used to construct two new variables, 
\begin{equation*}
V_1=\frac{X_1+X_2+X_3}{\sqrt3},
\qquad
V_2=\frac{X_4+X_5+X_6}{\sqrt3}.
\end{equation*}
These two variables are then used to draw the two conditions, with probabilities
\begin{equation*}
\mathbb P(D=d\mid X)=\prod_{j=1}^2\pi_j(X)^{d_j}\{1-\pi_j(X)\}^{1-d_j},
\qquad
\pi_j(X)=\frac12+\frac25\tanh(V_j),
\end{equation*}
so that each condition holds with probability between 10\% and 90\%. Moreover, by construction, weight invariance holds in this design. By Bayes' rule,
\begin{equation*}
f_{X\mid D=d}(x)=\frac{\mathbb P(D=d\mid X=x)f_X(x)}{p_0(d)},
\end{equation*}
so the density ratios between the pairs of groups that differ only in the first condition are
\begin{align*}
\frac{f_{X\mid D=(1,0)}(x)}{f_{X\mid D=(0,0)}(x)}
&=\frac{p_0(0,0)}{p_0(1,0)}\cdot\frac{\pi_1(x)\{1-\pi_2(x)\}}{\{1-\pi_1(x)\}\{1-\pi_2(x)\}}
=\frac{p_0(0,0)}{p_0(1,0)}\cdot\frac{\pi_1(x)}{1-\pi_1(x)},\\
\frac{f_{X\mid D=(1,1)}(x)}{f_{X\mid D=(0,1)}(x)}
&=\frac{p_0(0,1)}{p_0(1,1)}\cdot\frac{\pi_1(x)\pi_2(x)}{\{1-\pi_1(x)\}\pi_2(x)}
=\frac{p_0(0,1)}{p_0(1,1)}\cdot\frac{\pi_1(x)}{1-\pi_1(x)}.
\end{align*}
Both are proportional to $\pi_1(x)/\{1-\pi_1(x)\}$, so the density ratio for the first condition is the same, up to scale, whether or not the second condition is satisfied. The same argument applies to the second condition. Therefore, Assumption~\ref{ass:propinv} holds, with $\alpha_0^{(j)}(x)\propto\pi_j(x)/\{1-\pi_j(x)\}$. The outcome is modeled as
\begin{equation*}
Y=V_1+V_2+V_1V_2+D_1D_2+\varepsilon,
\qquad
\varepsilon\sim N(0,0.5^2),
\end{equation*}
so $\mu_0(X)=V_1+V_2+V_1V_2$ and $\tau_0=1$. The other covariates, $X_7,\ldots,X_{36}$, are noise that affects neither the conditions nor the outcome. Since random forests split on one covariate at a time, they have difficulty approximating functions of sums of covariates, which causes the nuisance estimates to converge slowly.

I cross-fit with $L=2$ folds, stratified by the four groups. All nuisance functions are estimated using random forests of 100 trees, where each tree is grown on a bootstrap sample of half the training data and considers half of the covariates at each split. For each nuisance function and fold, I select the minimum leaf size from $\{1,2,5,10,20,50,100,200,400\}$ to minimize out-of-bag loss, using squared error for the outcome regression and log loss for the classifiers. All probabilities are truncated to be in the interval $[0.001,0.999]$. As a benchmark, I also report the results from using the true $\mu_0$, $\alpha_0^{(1)}$, and $\alpha_0^{(2)}$. For each sample size $n\in\{4{,}000,8{,}000,16{,}000,32{,}000,64{,}000\}$, I conduct 192 Monte Carlo replications.

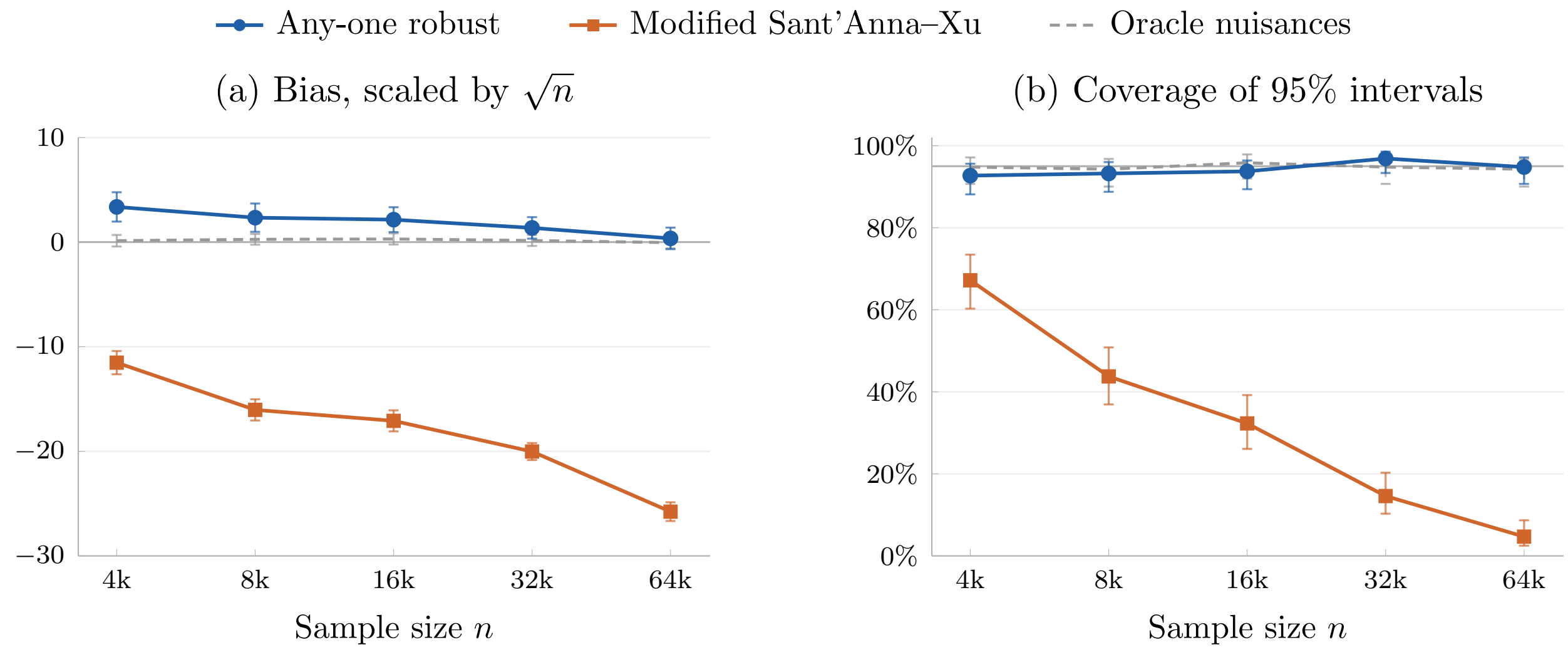
\begin{figure}[t]
\centering
{\footnotesize\legmr~Any-one robust\qquad\legsx~Modified Sant'Anna--Xu\qquad\legor~Oracle nuisances\par}
\vspace{0.4em}
\begin{tikzpicture}
  \begin{axis}[xmode=log,log basis x=2,simaxis,title={(a) Bias, scaled by $\sqrt n$},ymin=-30,ymax=10,ytick={-30,-20,-10,0,10}]
    \addplot[gray!60,line width=0.6pt,forget plot] coordinates {(3300,0) (78000,0)};
    \addplot[orline,error bars/.cd,y dir=both,y explicit] table[x=n,y=bias,y error=bias_ci]{data/diag_sim_oracle.dat};
    \addplot[sxline,error bars/.cd,y dir=both,y explicit] table[x=n,y=bias,y error=bias_ci]{data/diag_sim_diag.dat};
    \addplot[mrline,error bars/.cd,y dir=both,y explicit] table[x=n,y=bias,y error=bias_ci]{data/diag_sim_mr.dat};
  \end{axis}
\end{tikzpicture}\hfill
\begin{tikzpicture}
  \begin{axis}[xmode=log,log basis x=2,simaxis,title={(b) Coverage of 95\% intervals},ymin=0,ymax=1.02,
      ytick={0,0.2,0.4,0.6,0.8,1},yticklabels={0\%,20\%,40\%,60\%,80\%,100\%}]
    \addplot[gray!60,line width=0.6pt,forget plot] coordinates {(3300,0.95) (78000,0.95)};
    \addplot[orline,error bars/.cd,y dir=both,y explicit] table[x=n,y=coverage,y error minus=cover_minus,y error plus=cover_plus]{data/diag_sim_oracle.dat};
    \addplot[sxline,error bars/.cd,y dir=both,y explicit] table[x=n,y=coverage,y error minus=cover_minus,y error plus=cover_plus]{data/diag_sim_diag.dat};
    \addplot[mrline,error bars/.cd,y dir=both,y explicit] table[x=n,y=coverage,y error minus=cover_minus,y error plus=cover_plus]{data/diag_sim_mr.dat};
  \end{axis}
\end{tikzpicture}
\caption{Bias and coverage in the simulation}
\label{fig:sim-main}
\floatnote{The panels compare the any-one robust estimator, the modified Sant'Anna--Xu estimator, which differs only in that it estimates the weight for group $(0,0)$ directly, and the oracle estimator, which uses the true nuisance functions. In panel (a), the bars show $95\%$ Monte Carlo intervals. In panel (b), the bars show $95\%$ Wilson intervals. Each point is based on $192$ replications.}
\end{figure}

Figure~\ref{fig:sim-main} displays the results. The any-one robust estimator achieves close to nominal coverage at every sample size, but the modified Sant'Anna--Xu estimator has poor coverage, especially for larger sample sizes. The bias of the any-one robust estimator, scaled by $\sqrt n$, shrinks from $3.4$ at $n=4{,}000$ to $0.4$ at $n=64{,}000$, so the coverage of the 95\% confidence interval stays between 93\% and 97\%. For the modified Sant'Anna--Xu estimator, the scaled bias grows in magnitude from $-11.5$ to $-25.8$. As a result, the coverage falls from 67\% to 5\%.

\section{Empirical Application}\label{sec:application}

In this section, I apply my estimator to the 2020 change in how the United States Patent and Trademark Office (USPTO) assigns patent applications to examiners. Each application is reviewed by one examiner, who belongs to an art unit: a team of examiners that specializes in a narrow area of technology and reports to one supervisor. Previously, the USPTO had no formal rule for assigning applications, but on October 1, 2020, it introduced an algorithm that would route new applications to the examiner whose recent docket best matches the application's Cooperative Patent Classification (CPC) technology code.  The goal of this was to increase examiner specialization, which would then improve efficiency. However, even after the reform, continuation applications (those derived from earlier cases) were still generally routed to the examiner of the parent application.

\citet{pairolero2026automated} study whether automated routing increased examiner specialization by comparing new applications, which were more likely to be matched with examiners that had previously processed similar applications, with continuations, which were still generally assigned to the examiner of the parent application. Therefore, there are $C=2$ conditions: $D_1$ indicates whether an application is new rather than a continuation, and $D_2$ indicates whether it was assigned on or after October 1, 2020. The outcome $Y \in [0,1]$ is the cosine similarity between the CPC codes of the application and those of the applications its examiner reviewed in the previous year. We should expect the cosine similarity to be higher after the reform, because the routing algorithm is designed to match applications to examiners with similar dockets.

\subsection{Data and Estimation}

I reconstruct the sample of \citet{pairolero2026automated} from the USPTO's public Patent Examination Research Dataset, merged with CPC codes from PatentsView.\footnote{Using public data and the procedure in their Section~3, I obtain an estimate of 0.0221, well below their estimate of 0.0561. I am able to obtain a much closer estimate (0.0554) by making two modifications: First, I measure each examiner's experience over the 52 full weeks before assignment instead of the previous calendar year. I count each application once for every week in which the examiner took a qualifying office action. Second, I treat an application as new if all its parent applications (codes CON, CIP, or DIV) were filed under the Patent Cooperation Treaty.} It consists of applications filed before October 2020 and assigned to an examiner between 2018 and 2021. The public data do not identify the docketing transaction that assigns the examiner, so I approximate the assignment date using the docketing transactions before the first office action. My sample is close to theirs: it has 1{,}363{,}857 applications, compared with 1{,}334{,}391 in the original study, and the regression estimate is 0.0554, compared with 0.0561.

The regression of \citet{pairolero2026automated} assumes
\[
\mathbb E[Y_0(D)\mid D_1,T,A,M]=\lambda^{(1)}D_1+\lambda_T+\gamma_A+\eta_M,
\]
where $T$ is the quarter of assignment, $A$ is the art unit, $M$ is the docketing lag (the number of months between filing and assignment), and $D_2$ is determined by $T$. In their baseline specification, they exclude the docketing lag fixed effects, but their preferred specification uses them. I keep the quarter fixed effects but replace the art unit and docketing lag fixed effects with a nonparametric function of a high-dimensional covariate vector $X$:
\[
\mathbb E[Y_0(D)\mid X,D_1,T]=\mu_0(X)+\lambda_0^{(1)}D_1+\lambda_{0,T}.
\]
$X$ contains 144{,}020 covariates, including indicators for each inventional CPC code on the application and for four of its prefixes (for example, H04L~9/32 maps to H04L~9, H04L, H04, and H), art unit indicators, the number of CPC codes, the applicant's entity size (large, small, or micro), and indicators for each month of docketing lag.

Unlike the setting described before for two periods, this setting has 11 pre-reform quarters (2018Q1--2020Q3) and 5 post-reform quarters (2020Q4--2021Q4). Therefore, to apply my framework, I split the data into $2\times2$ comparisons, one for each pair of a pre-reform quarter $t$ and a post-reform quarter $t'$, where $D_2$ indicates assignment in $t'$, and then combine them, similar to how \citet{callaway2021difference} combine $2\times2$ comparisons into multi-period estimates in settings with staggered adoption. Each comparison has $C=2$ conditions and targets the effect on new applications assigned in $t'$. The fixed-effects regression estimates a weighted average of the effects on new applications assigned after the reform, with weights implied by the regression \citep{dechaisemartin2020two}. Therefore, to ensure all of the estimators target the same weighted average as \citet{pairolero2026automated}, I estimate each of the 55 comparisons with the any-one robust estimator and combine the estimates so that they have the same implicit weights.\footnote{The regression coefficient can be written as a weighted average of the 55 $2\times2$ comparisons, where the weight on each comparison is the regression's weight on its pre-reform quarter times its weight on its post-reform quarter. If $r_i$ is the residual from regressing the treatment indicator on the other regressors, the weight on a post-reform quarter is the sum of $r_i$ over its treated applications, and the weight on a pre-reform quarter is minus the sum of $r_i$ over its new applications. I normalize the pre- and post-reform quarter weights separately so that each set sums to one. I combine my estimates with these same weights. Within each comparison, I reweight all four groups by the $r_i$ that a treated application with the same covariates would receive.}

With multiple periods, the any-one robust estimator requires weight invariance to hold across quarters. There must be a single weight $\alpha_0^{(1)}$ for new applications that is the same in every quarter, and, for each quarter $t$, a weight $\alpha_{0,t}^{(2)}$ relative to a base quarter $b$ that is the same for new applications and continuations:
\[
f_{X\mid D_1=1,T=t}(x)\propto\alpha_0^{(1)}(x)f_{X\mid D_1=0,T=t}(x),
\qquad
f_{X\mid D_1=d,T=t}(x)\propto\alpha_{0,t}^{(2)}(x)f_{X\mid D_1=d,T=b}(x)
\]
for every quarter $t$ and $d\in\{0,1\}$. By reasoning similar to that in Section~\ref{sec:weights}, this requires that $X$ predict (i) whether an application is new in the same way across quarters and (ii) the quarter of assignment in the same way for new applications and continuations.

I estimate every nuisance function with a neural network that has two hidden layers with 512 and 256 units, respectively. I cross-fit with $L=5$ folds grouped by examiner, which ensures that no examiner appears both in $I_\ell$ and in the data used to fit the nuisance functions for $I_\ell$. Let $\mathcal U_\ell$ denote the untreated applications outside fold $I_\ell$ and $\mathcal F$ denote the aforementioned class of networks. I fit the following outcome regression:
\[
(\hat\mu_\ell,\hat\lambda^{(1)},\hat\lambda)\in\arg\min_{\mu\in\mathcal F,\ \lambda^{(1)},\ \lambda}\ \sum_{i\in\mathcal U_\ell}\bigl\{Y_i-\mu(X_i)-\lambda^{(1)}D_{1i}-\lambda_{T_i}\bigr\}^2.
\]
As in Section~\ref{sec:estimation}, I estimate the weight for new applications with a logistic classifier for $D_1$, fit on all observations outside $I_\ell$, in which the quarter indicators are included additively:
\[
(\hat g_\ell,\hat\kappa)\in\arg\min_{g\in\mathcal F,\ \kappa}\ \sum_{i\notin I_\ell}w_{D_{1i}}\Bigl[\log\bigl(1+e^{g(X_i)+\kappa_{T_i}}\bigr)-D_{1i}\bigl\{g(X_i)+\kappa_{T_i}\bigr\}\Bigr],
\qquad
\hat\alpha_\ell^{(1)}(x)=\exp\{\hat g_\ell(x)\},
\]
where $w_1$ and $w_0$ are the inverse shares of new applications and continuations. These class weights only shift $\hat g_\ell$ by a constant, which changes only the scale of $\hat\alpha_\ell^{(1)}$. I estimate the quarter weights jointly with one multinomial classifier over all 16 quarters, in which $D_1$ is included additively:
\begin{gather*}
(\hat h_\ell,\hat\rho)\in\arg\min_{h,\ \rho}\ \sum_{i\notin I_\ell}\Bigl[\log\sum_{s}e^{h_s(X_i)+\rho_sD_{1i}}-h_{T_i}(X_i)-\rho_{T_i}D_{1i}\Bigr],\\
\hat\alpha_{\ell,t}^{(2)}(x)=\exp\{\hat h_{\ell,t}(x)-\hat h_{\ell,b}(x)\},
\end{gather*}
where $h=(h_1,\ldots,h_{16})$ has the same architecture as the networks in $\mathcal F$ but with 16 outputs. The time weight for a comparison between quarters $t$ and $t'$ is then $\exp\{\hat h_{\ell,t'}(x)-\hat h_{\ell,t}(x)\}$. I cap $\hat\alpha_\ell^{(1)}$ at 100 times its median in $I_\ell$ and each time weight at 100 times its median in the relevant cell in order to limit the influence of extreme weights. Standard errors are clustered by art unit in case applications examined in the same art unit are correlated.

For comparison, I also use the (unmodified) Sant'Anna--Xu estimator. Because it assumes neither constant conditional parallel trends nor weight invariance, I estimate it instead by fitting a separate outcome regression for each of the 27 untreated $(D_1,T)$ cells $c$,
\[
\hat m_{\ell,c}\in\arg\min_{m\in\mathcal F}\ \sum_{i\notin I_\ell:\ (D_{1i},T_i)=c}\bigl\{Y_i-m(X_i)\bigr\}^2,
\]
and estimate the weights with one multinomial classifier $\tilde h$ over all 32 cells. The weight from cell $c$ to treated cell $c'$ is $\exp\{\tilde h_{\ell,c'}(x)-\tilde h_{\ell,c}(x)\}$. 
\subsection{Results}

Table~\ref{tab:uspto} reports the main estimates. Without controlling for the docketing lag, the any-one robust estimate is modestly smaller than the regression estimate. Once the docketing lag controls are included, the any-one robust estimate drops to 0.0337, which is roughly 40\% smaller than the regression estimate of 0.0554 and slightly below the Sant'Anna--Xu estimate of 0.0377. Thus, while automated routing did increase examiner specialization, the estimated effect is smaller after flexibly adjusting for application characteristics, and much smaller once the docketing lag is included. 

\begin{table}[t]
\centering
\caption{Automated routing and examiner specialization}
\label{tab:uspto}
\vspace{0.4em}
\small
\begin{threeparttable}
\begin{tabular*}{0.8\textwidth}{@{\extracolsep{\fill}}lcc@{}}
\toprule
& (1) & (2)\\
& Without lag & With lag\\
\midrule
Regression & 0.0648 (0.0023) & 0.0554 (0.0023)\\
Any-one robust & 0.0540 (0.0019) & 0.0337 (0.0019)\\
Sant'Anna--Xu & 0.0573 (0.0020) & 0.0377 (0.0021)\\
\bottomrule
\end{tabular*}
\begin{tablenotes}[flushleft]
\setstretch{1}\footnotesize
\item \textit{Notes:} The regression includes art unit and quarter fixed effects. For both weighted estimators, $X$ includes art unit, CPC codes and their prefixes, the number of codes, and entity size. Column (2) adds indicators for each month of lag to all three specifications and the lag in months to $X$. Standard errors in parentheses are clustered by art unit.
\end{tablenotes}
\end{threeparttable}
\end{table}

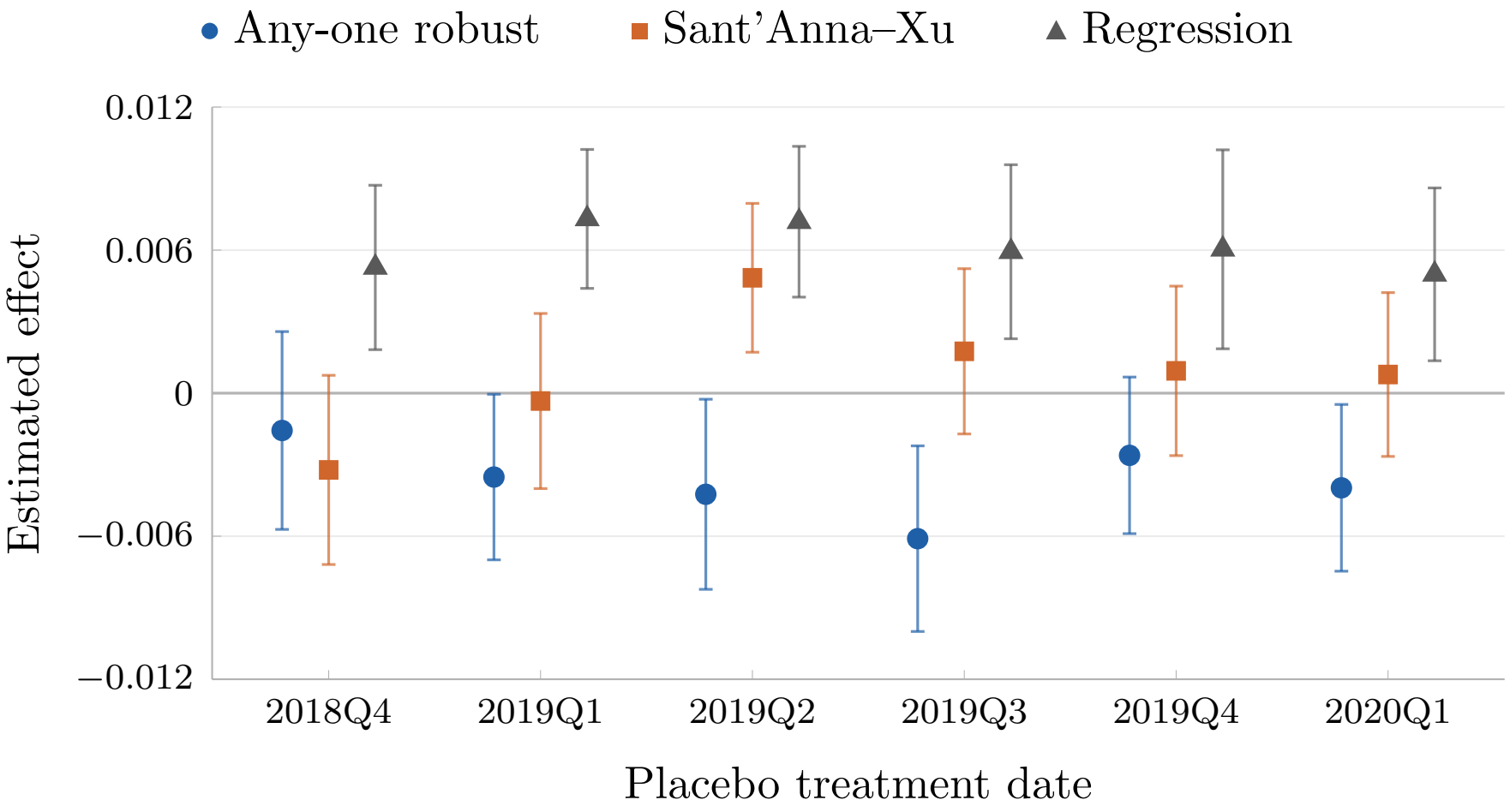
\begin{figure}[t]
\centering
{\footnotesize\legmrpt~Any-one robust\qquad\legsxpt~Sant'Anna--Xu\qquad\legregpt~Regression\par}
\vspace{0.4em}
\begin{tikzpicture}
  \begin{axis}[placeboaxis]
    \addplot[gray!60,line width=0.6pt,forget plot] coordinates {(0.45,0) (6.55,0)};
    \addplot[only marks,regline,error bars/.cd,y dir=both,y explicit] table[x expr=\thisrow{k}+0.22,y=reg,y error=reg_ci]{data/placebo_plot_lagx_cluster.dat};
    \addplot[only marks,sxline,error bars/.cd,y dir=both,y explicit] table[x expr=\thisrow{k},y=sx,y error=sx_ci]{data/placebo_plot_lagx_cluster.dat};
    \addplot[only marks,mrline,error bars/.cd,y dir=both,y explicit] table[x expr=\thisrow{k}-0.22,y=mr,y error=mr_ci]{data/placebo_plot_lagx_cluster.dat};
  \end{axis}
\end{tikzpicture}
\caption{Placebo tests with earlier treatment dates}
\label{fig:uspto-placebo}
\floatnote{Each point shows the estimated effect when the treatment date is set to the start of the indicated quarter, using only applications assigned before the actual reform and filed before the placebo date, with the same covariates as in column (2) of Table~\ref{tab:uspto}. The bars show $95\%$ confidence intervals, with standard errors clustered by art unit.}
\end{figure}

If the identifying assumptions hold, an estimator should find no effect on dates when no policy changed. I test this by backdating the treatment to each of the six quarters in the pre-treatment period, which span from the fourth quarter of 2018 to the first quarter of 2020. Figure~\ref{fig:uspto-placebo} plots the results. All six estimates from the regression are statistically significant at the 5\% level, even after a Holm correction for multiple testing. Both weighted estimators perform markedly better. For the any-one robust estimator, four of the six estimates are significant at the 5\% level before the Holm correction and only one is significant after correction. For the Sant'Anna--Xu estimator, only one estimate is significant both before and after the Holm correction. Though the Sant'Anna--Xu estimator appears to perform slightly better, this does not guarantee that its confidence intervals are correct for the main results. Since it is only first-order Neyman orthogonal, its nuisance functions may converge slowly, causing the confidence intervals to undercover.

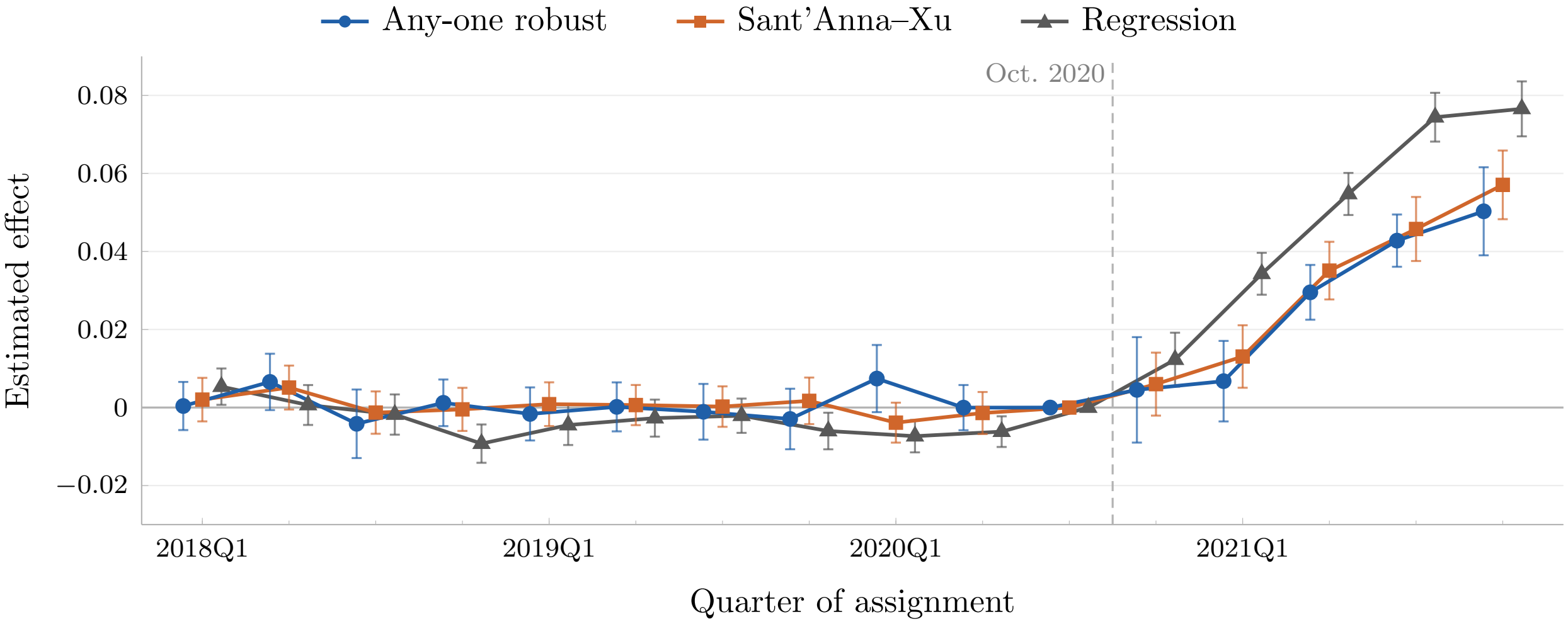
\begin{figure}[!tb]
\centering
{\footnotesize\legmr~Any-one robust\qquad\legsx~Sant'Anna--Xu\qquad\legreg~Regression\par}
\vspace{0.4em}
\begin{tikzpicture}
  \begin{axis}[esaxis]
    \addplot[gray!60,line width=0.6pt,forget plot] coordinates {(0.3,0) (16.7,0)};
    \addplot[gray!60,densely dashed,line width=0.6pt,forget plot] coordinates {(11.5,-0.03) (11.5,0.09)};
    \node[font=\scriptsize,text=gray,anchor=north east,inner sep=2pt] at (axis cs:11.5,0.09) {Oct.\ 2020};
    \addplot[regline,error bars/.cd,y dir=both,y explicit] table[x expr=\thisrow{k}+0.22,y=reg,y error=reg_ci]{data/uspto_es_lag_cluster.dat};
    \addplot[sxline,error bars/.cd,y dir=both,y explicit] table[x expr=\thisrow{k},y=sx,y error=sx_ci]{data/uspto_es_lag_cluster.dat};
    \addplot[mrline,error bars/.cd,y dir=both,y explicit] table[x expr=\thisrow{k}-0.22,y=mr,y error=mr_ci]{data/uspto_es_lag_cluster.dat};
  \end{axis}
\end{tikzpicture}
\caption{Event study for automated routing}
\label{fig:uspto-es}
\floatnote{Each point compares a given quarter with 2020Q3, the last pre-reform quarter, using the same fitted nuisance functions as in column (2) of Table~\ref{tab:uspto} without the regression weights. The bars show $95\%$ confidence intervals, with standard errors clustered by art unit.}
\end{figure}

Finally, Figure~\ref{fig:uspto-es} presents event-study results. None of the 10 pre-reform estimates is significant at the 5\% level for either the any-one robust or Sant'Anna--Xu estimators, whereas 5 of the 10 regression estimates are. After the reform, the any-one robust estimate rises from 0.005 in 2020Q4 to 0.050 in 2021Q4, with the Sant'Anna--Xu estimates following a similar trajectory. The regression estimate climbs much more steeply, reaching 0.077 in 2021Q4. This is in line with the aggregate estimate being too large.

\section{Conclusion}\label{sec:conclusion}
In this paper, I develop a framework for estimating the average treatment effect on the treated in settings where treatment requires $C$ conditions to be satisfied. It also unifies the doubly robust and double/debiased machine learning literatures.  By combining a single nonparametric outcome regression with $C$ density-ratio weights, one for each condition, the resulting estimator is any-one robust: it is consistent as long as at least one of the $C+1$ nuisance functions is consistently estimated. Furthermore, the estimating score is Neyman orthogonal of order $C$, meaning that it is possible to achieve root-$n$ asymptotic normality whenever the product of the $C+1$ nuisance estimation errors is $o_p(n^{-1/2})$. This relaxes the convergence rate requirement of double/debiased machine learning and is useful when the nuisance functions converge slowly.

I demonstrate that these properties are important for practical purposes in a simulation study and an empirical application. In the simulation, which uses slowly converging random forests, the any-one robust estimator maintains near-nominal coverage across all sample sizes. On the other hand, the modified Sant'Anna--Xu estimator, which is only Neyman orthogonal of order one, undercovers. In the application to the USPTO's switch to automated examiner assignment, I show that flexibly adjusting for 144{,}020 covariates with neural networks reduces the estimated increase in examiner specialization by roughly 40\% relative to the difference-in-differences estimate.

In the future, it would be interesting to develop specification tests for the weight invariance and constant conditional parallel trends assumptions. This could help applied researchers assess when the framework is appropriate. Additionally, this paper shows that higher-order Neyman orthogonality can emerge naturally from the structure of the problem without bias-correction terms. It could be interesting to identify other settings where this is also possible.

\bibliography{references}

\newcommand{\EN}[2]{\mathbb E\left[\mathbf 1\{D=d^S\}\{Y-#1(X)\}\prod_{j\notin S}#2^{(j)}(X)\right]}
\newcommand{\ED}[1]{\mathbb E\left[\mathbf 1\{D=d^S\}\prod_{j\notin S}#1^{(j)}(X)\right]}
\newcommand{\EM}{\mathbb E\left[\mathbf 1\{D=d^S\}\{\mu_0(X)-\mu(X)\}\prod_{j\notin S}\alpha^{(j)}(X)\right]}
\newcommand{\Rat}[2]{\frac{\EN{#1}{#2}}{\ED{#2}}}
\newcommand{\SN}{\sum_{i\in I_\ell}\mathbf 1\{D_i=d^S\}\{Y_i-\hat\mu_\ell(X_i)\}\prod_{j\notin S}\hat\alpha_\ell^{(j)}(X_i)}
\newcommand{\SD}{\sum_{i\in I_\ell}\mathbf 1\{D_i=d^S\}\prod_{j\notin S}\hat\alpha_\ell^{(j)}(X_i)}
\newcommand{\SNs}{\sum_{i\in I_\ell}\mathbf 1\{D_i=d^S\}\{Y_i-\mu_\star(X_i)\}\prod_{j\notin S}\alpha_\star^{(j)}(X_i)}
\newcommand{\FRat}{\frac{\SN}{\SD}}
\newcommand{\Cw}[3]{\mathbf 1\{D=d^S\}\prod_{j\notin S}#2^{(j)}(X)\left\{Y-#1(X)-#3\right\}}
\newcommand{\Ci}[3]{\mathbf 1\{D_i=d^S\}\prod_{j\notin S}#2^{(j)}(X_i)\left\{Y_i-#1(X_i)-#3\right\}}
\newcommand{\DiffA}{\{Y-\hat\mu_\ell(X)\}\prod_{j\notin S}\hat\alpha_\ell^{(j)}(X)}
\newcommand{\DiffB}{\{Y-\mu_\star(X)\}\prod_{j\notin S}\alpha_\star^{(j)}(X)}
\newcommand{\DiffiA}{\{Y_i-\hat\mu_\ell(X_i)\}\prod_{j\notin S}\hat\alpha_\ell^{(j)}(X_i)}
\newcommand{\DiffiB}{\{Y_i-\mu_\star(X_i)\}\prod_{j\notin S}\alpha_\star^{(j)}(X_i)}
\newcommand{\Diff}{\mathbf 1\{D=d^S\}\left[\{Y-\hat\mu_\ell(X)\}\prod_{j\notin S}\hat\alpha_\ell^{(j)}(X)-\{Y-\mu_\star(X)\}\prod_{j\notin S}\alpha_\star^{(j)}(X)\right]}
\newcommand{\Diffi}{\mathbf 1\{D_i=d^S\}\left[\{Y_i-\hat\mu_\ell(X_i)\}\prod_{j\notin S}\hat\alpha_\ell^{(j)}(X_i)-\{Y_i-\mu_\star(X_i)\}\prod_{j\notin S}\alpha_\star^{(j)}(X_i)\right]}
\newcommand{\WDiff}{\mathbf 1\{D=d^S\}\left\{\prod_{j\notin S}\hat\alpha_\ell^{(j)}(X)-\prod_{j\notin S}\alpha_\star^{(j)}(X)\right\}}
\newcommand{\WDiffi}{\mathbf 1\{D_i=d^S\}\left\{\prod_{j\notin S}\hat\alpha_\ell^{(j)}(X_i)-\prod_{j\notin S}\alpha_\star^{(j)}(X_i)\right\}}
\newcommand{\Interp}{\big[\alpha^{(j)}(X)+t_j\{\alpha_0^{(j)}(X)-\alpha^{(j)}(X)\}\big]}
\newcommand{\Cond}{\{W_i:i\notin I_\ell\}}
\newcommand{\Ratz}{\frac{\mathbb E\left[\{\mu_0(X)-\mu(X)\}\prod_{j\in S}\alpha_0^{(j)}(X)\prod_{j\notin S}\alpha^{(j)}(X)\,\middle|\,D=\mathbf 0_C\right]}{\mathbb E\left[\prod_{j\in S}\alpha_0^{(j)}(X)\prod_{j\notin S}\alpha^{(j)}(X)\,\middle|\,D=\mathbf 0_C\right]}}

\appendix
\allowdisplaybreaks[1]

\section{Proofs}\label{app:proofs}

As in Section~\ref{sec:theory}, when an expectation or a norm involves fitted nuisance functions, the fitted functions are held fixed and the expectation is over a new observation. For example, $\mathbb E[\psi(W,\hat\mu_\ell,\hat\alpha_\ell,\tau_0)]$ is the expected score when $\hat\mu_\ell$ and $\hat\alpha_\ell$ are treated as fixed functions. We also assume that the denominators of the estimator in \eqref{eq:estimator} and of the score at the fitted functions are positive. By Lemma~\ref{lem:convergence} and \eqref{eq:positive-normalizers}, this holds with probability approaching one, so it does not affect the results.

\begin{lemma}[Bias formula]\label{lem:bias}
Suppose Assumptions~\ref{ass:consistency}--\ref{ass:moments} hold, that $\|\mu\|_q$ and every $\|\alpha^{(j)}\|_{q_j}$ are finite, and that the denominators in \eqref{eq:score} are positive. Then
\begin{equation}\label{eq:population-bias}
\begin{aligned}
&\mathbb E[\psi(W,\mu,\alpha,\tau_0)]\\
&\quad=-\sum_{S\subseteq\{1,\ldots,C\}}(-1)^{|S|+C}\Ratz.
\end{aligned}
\end{equation}
\end{lemma}

\begin{proof}[Proof of Lemma~\ref{lem:bias}]
First we will write the expected score as a sum of three terms. By Assumptions~\ref{ass:consistency} and~\ref{ass:outcome}, $Y=Y_0(d^S)$ in every untreated group $d^S$, and
\[
\mathbb E[Y\mid X,D=d^S]=\mu_0(X)+\sum_{\emptyset\ne T\subseteq S}\lambda_0^{(T)}.
\]
In the treated group, $Y=Y_1(\mathbf 1_C)$, so by the definition of $\tau_0$,
\[
\mathbb E[Y\mid D=\mathbf 1_C]
=\underbrace{\mathbb E[Y_1(\mathbf 1_C)-Y_0(\mathbf 1_C)\mid D=\mathbf 1_C]}_{=\tau_0}
+\mathbb E[\mu_0(X)\mid D=\mathbf 1_C]+\sum_{\emptyset\ne T\subsetneq\{1,\ldots,C\}}\lambda_0^{(T)}.
\]
Since the weights only depend on $X$, the law of iterated expectations then gives, for every $S$,
\begin{align*}
\Rat{\mu}{\alpha}
={}&\frac{\EM}{\ED{\alpha}}\\
&+\sum_{\substack{\emptyset\ne T\subseteq S\\T\ne\{1,\ldots,C\}}}\lambda_0^{(T)}
+\mathbf 1\{S=\{1,\ldots,C\}\}\tau_0.
\end{align*}
Substituting this into the score, we have that
\[
\mathbb E[\psi(W,\mu,\alpha,\tau_0)]=A_1+A_2+A_3,
\]
where
\begin{align*}
A_1&=-\sum_{S\subseteq\{1,\ldots,C\}}(-1)^{|S|+C}\frac{\EM}{\ED{\alpha}},\\
A_2&=-\sum_{S\subseteq\{1,\ldots,C\}}(-1)^{|S|+C}\sum_{\substack{\emptyset\ne T\subseteq S\\T\ne\{1,\ldots,C\}}}\lambda_0^{(T)},\\
A_3&=\tau_0-(-1)^{2C}\tau_0.
\end{align*}
Now we show that every expectation contained in $A_1$ is finite. For $S=\{1,\ldots,C\}$ there are no weights, and by Assumption~\ref{ass:outcome} and conditional Jensen's inequality,
\[
\mathbb E[|\mu_0(X)|\mid D=\mathbf 1_C]\leq\mathbb E[|Y_0(\mathbf 1_C)|\mid D=\mathbf 1_C]+\sum_T|\lambda_0^{(T)}|<\infty,
\]
since $\tau_0$ and $\mathbb E[Y\mid D=\mathbf 1_C]$ are finite. Also, $\mathbb E[|\mu(X)|\mid D=\mathbf 1_C]\leq\|\mu\|_q/p_0(\mathbf 1_C)<\infty$. For $S\ne\{1,\ldots,C\}$, conditional Jensen's inequality gives
\[
|\mu_0(X)|\leq\mathbb E[|Y|\mid X,D=d^S]+\sum_T|\lambda_0^{(T)}|,
\]
so by the generalized H\"older's inequality,
\[
\mathbb E\left[\mathbf 1\{D=d^S\}|\mu_0(X)-\mu(X)|\prod_{j\notin S}|\alpha^{(j)}(X)|\right]
\leq\Bigg(\underbrace{\|Y\|_q}_{<\infty}+\underbrace{\|\mu\|_q}_{<\infty}+\sum_T|\lambda_0^{(T)}|\Bigg)\prod_{j\notin S}\underbrace{\|\alpha^{(j)}\|_{q_j}}_{<\infty}.
\]

Now we will show that $A_2=A_3=0$. Clearly $A_3=0$, since $(-1)^{2C}=1$. For $A_2$, we exchange the order of summation, and for each proper subset $T$ we pick some $k\notin T$. The sets $S\supseteq T$ that contain $k$ are the sets $S\cup\{k\}$ with $S\supseteq T$ and $k\notin S$, so
\begin{align*}
A_2&=-\sum_{\emptyset\ne T\subsetneq\{1,\ldots,C\}}\lambda_0^{(T)}\sum_{S\supseteq T}(-1)^{|S|+C}\\
&=-\sum_{\emptyset\ne T\subsetneq\{1,\ldots,C\}}\lambda_0^{(T)}\sum_{\substack{S\supseteq T\\k\notin S}}\underbrace{\left\{(-1)^{|S|+C}+(-1)^{|S|+1+C}\right\}}_{=0}=0.
\end{align*}

Finally, we will show that $A_1$ is equal to the right-hand side of \eqref{eq:population-bias}. Applying Assumption~\ref{ass:propinv} to the elements of $S$ one at a time gives $f_{X\mid D=d^S}(x)\propto\prod_{j\in S}\alpha_0^{(j)}(x)f_{X\mid D=\mathbf 0_C}(x)$. Since $f_{X\mid D=d^S}$ integrates to one, this means that
\begin{equation}\label{eq:density-identity}
f_{X\mid D=d^S}(x)
=\frac{\prod_{j\in S}\alpha_0^{(j)}(x)f_{X\mid D=\mathbf 0_C}(x)}{\mathbb E\left[\prod_{j\in S}\alpha_0^{(j)}(X)\,\middle|\,D=\mathbf 0_C\right]}.
\end{equation} So for every function $h$ with $\mathbb E[\mathbf 1\{D=d^S\}|h(X)|]<\infty$,
\[
\mathbb E[\mathbf 1\{D=d^S\}h(X)]
=\frac{p_0(d^S)}{\mathbb E\left[\prod_{j\in S}\alpha_0^{(j)}(X)\,\middle|\,D=\mathbf 0_C\right]}\,\mathbb E\left[h(X)\prod_{j\in S}\alpha_0^{(j)}(X)\,\middle|\,D=\mathbf 0_C\right].
\]
Taking $h(X)=\{\mu_0(X)-\mu(X)\}\prod_{j\notin S}\alpha^{(j)}(X)$ and $h(X)=\prod_{j\notin S}\alpha^{(j)}(X)$ gives
\begin{align*}
&\EM\\
&\quad=\frac{p_0(d^S)}{\mathbb E\left[\prod_{j\in S}\alpha_0^{(j)}(X)\,\middle|\,D=\mathbf 0_C\right]}\\
&\qquad\times\mathbb E\left[\{\mu_0(X)-\mu(X)\}\prod_{j\in S}\alpha_0^{(j)}(X)\prod_{j\notin S}\alpha^{(j)}(X)\,\middle|\,D=\mathbf 0_C\right],\\
&\ED{\alpha}\\
&\quad=\frac{p_0(d^S)}{\mathbb E\left[\prod_{j\in S}\alpha_0^{(j)}(X)\,\middle|\,D=\mathbf 0_C\right]}\\
&\qquad\times\mathbb E\left[\prod_{j\in S}\alpha_0^{(j)}(X)\prod_{j\notin S}\alpha^{(j)}(X)\,\middle|\,D=\mathbf 0_C\right],
\end{align*}
so dividing the first by the second,
\begin{align*}
&\frac{\EM}{\ED{\alpha}}\\
&\quad=\Ratz.
\end{align*}
Therefore, $\mathbb E[\psi(W,\mu,\alpha,\tau_0)]=A_1$ is equal to the right-hand side of \eqref{eq:population-bias}.
\end{proof}

\begin{proof}[Proof of Theorem~\ref{thm:robustness}]
By Lemma~\ref{lem:bias}, the expected score is given by \eqref{eq:population-bias}, so it remains to show that the right-hand side of \eqref{eq:population-bias} is zero if $\mu=\mu_0$ or if $\alpha^{(k)}\propto\alpha_0^{(k)}$ for some $k$.

If $\mu=\mu_0$, every numerator in \eqref{eq:population-bias} is zero, so we are done. Now suppose that $\alpha^{(k)}\propto\alpha_0^{(k)}$. Since the score does not depend on the scale of the weights, we can take $\alpha^{(k)}=\alpha_0^{(k)}$. Then for every $S$ with $k\notin S$,
\[
\prod_{j\in S}\alpha_0^{(j)}\prod_{j\notin S}\alpha^{(j)}
=\prod_{j\in S\cup\{k\}}\alpha_0^{(j)}\prod_{j\notin S\cup\{k\}}\alpha^{(j)},
\]
so the ratios for $S$ and $S\cup\{k\}$ in \eqref{eq:population-bias} are equal. Pairing every $S$ that does not contain $k$ with $S\cup\{k\}$, we then have that
\begin{align*}
\mathbb E[\psi(W,\mu,\alpha,\tau_0)]
&=-\sum_{S\not\ni k}\underbrace{\left\{(-1)^{|S|+C}+(-1)^{|S|+1+C}\right\}}_{=0}\\
&\qquad\times\Ratz=0.
\end{align*}
\end{proof}

\begin{lemma}[Convergence]\label{lem:convergence}
Suppose Assumptions~\ref{ass:moments} and~\ref{ass:firststage} hold. Then, for every $j$,
\[
\max_{1\leq\ell\leq L}\|\hat\alpha_\ell^{(j)}\|_{q_j}=O_p(1),
\]
and for every $S\subseteq\{1,\ldots,C\}$ and every fold $\ell$,
\begin{gather}
\left\|\Diff\right\|_2=o_p(1),\label{eq:score-convergence}\\
\left\|\WDiff\right\|_2=o_p(1),\label{eq:weight-convergence}\\
\begin{aligned}
&\EN{\hat\mu_\ell}{\hat\alpha_\ell}\xrightarrow{p}\EN{\mu_\star}{\alpha_\star},\\
&\ED{\hat\alpha_\ell}\xrightarrow{p}\ED{\alpha_\star},
\end{aligned}\label{eq:normalizer-convergence}\\
\begin{aligned}
&\frac1{n_\ell}\sum_{i\in I_\ell}\mathbf 1\{D_i=d^S\}\Big[\DiffiA-\DiffiB\Big]^2=o_p(1),\\
&\frac1{n_\ell}\sum_{i\in I_\ell}\left(\WDiffi\right)^2=o_p(1),
\end{aligned}\label{eq:empirical-score-convergence}\\
\begin{aligned}
&\frac1{n_\ell}\SN\xrightarrow{p}\EN{\mu_\star}{\alpha_\star},\\
&\frac1{n_\ell}\SD\xrightarrow{p}\ED{\alpha_\star}.
\end{aligned}\label{eq:fold-averages}
\end{gather}
\end{lemma}

\begin{proof}[Proof of Lemma~\ref{lem:convergence}]
First we will show that the fitted weights are bounded. By Assumption~\ref{ass:firststage}(ii) and the triangle inequality,
\[
\max_{1\leq\ell\leq L}\|\hat\alpha_\ell^{(j)}\|_{q_j}
\leq\underbrace{\|\alpha_\star^{(j)}\|_{q_j}}_{<\infty}
+\underbrace{\max_{1\leq\ell\leq L}\|\hat\alpha_\ell^{(j)}-\alpha_\star^{(j)}\|_{q_j}}_{o_p(1)}
=O_p(1).
\]

Next we will show \eqref{eq:score-convergence}--\eqref{eq:normalizer-convergence}. We have that
\[
\Diff=A_1+A_2,
\]
where
\begin{align*}
A_1&=\mathbf 1\{D=d^S\}\{\mu_\star(X)-\hat\mu_\ell(X)\}\prod_{j\notin S}\hat\alpha_\ell^{(j)}(X),\\
A_2&=\{Y-\mu_\star(X)\}\WDiff.
\end{align*}
To bound $A_2$, we change the factors of the product one at a time, which gives
\[
\prod_{j\notin S}\hat\alpha_\ell^{(j)}
-\prod_{j\notin S}\alpha_\star^{(j)}
=\sum_{k\notin S}(\hat\alpha_\ell^{(k)}-\alpha_\star^{(k)})
\prod_{\substack{j\notin S\\j<k}}\hat\alpha_\ell^{(j)}
\prod_{\substack{j\notin S\\j>k}}\alpha_\star^{(j)}.
\]
Since $1/q+\sum_{j\notin S}1/q_j\leq1/2$, the generalized H\"older's inequality, with the remaining exponent assigned to the constant function one, then gives
\begin{align*}
\|A_1\|_2&\leq\underbrace{\|\hat\mu_\ell-\mu_\star\|_q}_{o_p(1)}
\prod_{j\notin S}\underbrace{\|\hat\alpha_\ell^{(j)}\|_{q_j}}_{O_p(1)}=o_p(1),\\
\|A_2\|_2&\leq\sum_{k\notin S}
\underbrace{\|Y-\mu_\star\|_q}_{<\infty}
\underbrace{\|\hat\alpha_\ell^{(k)}-\alpha_\star^{(k)}\|_{q_k}}_{o_p(1)}
\prod_{\substack{j\notin S\\j<k}}
\underbrace{\|\hat\alpha_\ell^{(j)}\|_{q_j}}_{O_p(1)}
\prod_{\substack{j\notin S\\j>k}}
\underbrace{\|\alpha_\star^{(j)}\|_{q_j}}_{<\infty}
=o_p(1).
\end{align*}
Therefore, by the triangle inequality, \eqref{eq:score-convergence} holds. The same bound as for $A_2$, without the factor $Y-\mu_\star$, gives \eqref{eq:weight-convergence}. Since $|\mathbb E[V]|\leq\|V\|_2$ for any random variable $V$,
\begin{align*}
&\Bigg|\EN{\hat\mu_\ell}{\hat\alpha_\ell}\\
&\qquad-\EN{\mu_\star}{\alpha_\star}\Bigg|\\
&\qquad\leq\left\|\Diff\right\|_2,\\
&\left|\ED{\hat\alpha_\ell}-\ED{\alpha_\star}\right|\\
&\qquad\leq\left\|\WDiff\right\|_2,
\end{align*}
so \eqref{eq:score-convergence} and \eqref{eq:weight-convergence} give \eqref{eq:normalizer-convergence}.

Now we will show \eqref{eq:empirical-score-convergence}. Conditional on $\Cond$, the fitted functions are fixed and the observations in $I_\ell$ are i.i.d. So the conditional expectation of the first average in \eqref{eq:empirical-score-convergence}, given $\Cond$, is
\begin{align*}
&\mathbb E\left[\mathbf 1\{D=d^S\}\Big[\DiffA-\DiffB\Big]^2\right]\\
&\qquad=\left\|\Diff\right\|_2^2,
\end{align*}
which is $o_p(1)$ by \eqref{eq:score-convergence}. So for every $\varepsilon>0$, by conditional Markov's inequality,
\begin{align*}
&\mathbb P\Bigg(\frac1{n_\ell}\sum_{i\in I_\ell}\mathbf 1\{D_i=d^S\}\Big[\DiffiA\\
&\qquad\qquad-\DiffiB\Big]^2>\varepsilon\Bigg)\\
&\quad=\mathbb E\Bigg[\mathbb P\Bigg(\frac1{n_\ell}\sum_{i\in I_\ell}\mathbf 1\{D_i=d^S\}\Big[\DiffiA\\
&\qquad\qquad-\DiffiB\Big]^2>\varepsilon\,\Bigg|\,\Cond\Bigg)\Bigg]\\
&\quad\leq\mathbb E\Bigg[\min\Bigg\{1,\varepsilon^{-1}\Bigg\|\mathbf 1\{D=d^S\}\Big[\DiffA\\
&\qquad\qquad-\DiffB\Big]\Bigg\|_2^2\Bigg\}\Bigg]\to0,
\end{align*}
where the limit follows from dominated convergence, since the minimum is at most one and is $o_p(1)$. This is the first line of \eqref{eq:empirical-score-convergence}. The same argument, using \eqref{eq:weight-convergence}, gives the second line.

Finally, we will show \eqref{eq:fold-averages}. We have that
\begin{align*}
&\frac1{n_\ell}\SN\\
&\qquad-\EN{\mu_\star}{\alpha_\star}=B_1+B_2,
\end{align*}
where
\begin{align*}
B_1&=\frac1{n_\ell}\sum_{i\in I_\ell}\Diffi,\\
B_2&=\frac1{n_\ell}\SNs\\
&\quad-\EN{\mu_\star}{\alpha_\star}.
\end{align*}
By Cauchy--Schwarz and \eqref{eq:empirical-score-convergence},
\begin{align*}
|B_1|&\leq\left\{\frac1{n_\ell}\sum_{i\in I_\ell}\mathbf 1\{D_i=d^S\}\Big[\DiffiA-\DiffiB\Big]^2\right\}^{1/2}\\
&=o_p(1).
\end{align*} The summands of the average in $B_2$ are i.i.d.\ with finite mean, so $B_2=o_p(1)$ by the law of large numbers. Therefore, the first line of \eqref{eq:fold-averages} holds. The same argument, without $Y-\hat\mu_\ell$ and $Y-\mu_\star$, gives the second line.
\end{proof}

\begin{proof}[Proof of Theorem~\ref{thm:consistency}]
First we will write $\tau_0$ in terms of the limits $(\mu_\star,\alpha_\star)$. By Assumptions~\ref{ass:consistency}--\ref{ass:moments} and~\ref{ass:firststage}, Lemma~\ref{lem:bias} applies at $(\mu_\star,\alpha_\star)$, so by Assumption~\ref{ass:correct} and the proof of Theorem~\ref{thm:robustness}, $\mathbb E[\psi(W,\mu_\star,\alpha_\star,\tau_0)]=0$. By \eqref{eq:score}, this means that
\[
\tau_0=\sum_{S\subseteq\{1,\ldots,C\}}(-1)^{|S|+C}\Rat{\mu_\star}{\alpha_\star}.
\]
Since $\sum_\ell n_\ell/n=1$, \eqref{eq:estimator} then gives
\begin{align*}
\hat\tau-\tau_0={}&\sum_{\ell=1}^L\frac{n_\ell}{n}\sum_{S\subseteq\{1,\ldots,C\}}(-1)^{|S|+C}\\
&\times\Bigg\{\FRat\\
&\qquad-\Rat{\mu_\star}{\alpha_\star}\Bigg\}.
\end{align*}

Now we will show that the term in braces is $o_p(1)$ for each $\ell$ and $S$. We have that the term in braces is $A_1+A_2$, where
\begin{align*}
A_1={}&\left\{\frac1{n_\ell}\SN\right.\\
&\qquad\left.-\EN{\mu_\star}{\alpha_\star}\right\}\\
&\times\left\{\frac1{n_\ell}\SD\right\}^{-1},\\
A_2={}&-\Rat{\mu_\star}{\alpha_\star}\\
&\times\left\{\frac1{n_\ell}\SD\right.\\
&\qquad\left.-\ED{\alpha_\star}\right\}\\
&\times\left\{\frac1{n_\ell}\SD\right\}^{-1}.
\end{align*}
By \eqref{eq:fold-averages},
\begin{align*}
&\frac1{n_\ell}\SN\\
&\qquad-\EN{\mu_\star}{\alpha_\star}=o_p(1),\\
&\frac1{n_\ell}\SD-\ED{\alpha_\star}=o_p(1),
\end{align*}
and $\ED{\alpha_\star}>0$ by \eqref{eq:positive-normalizers}. Thus,
\begin{align*}
A_1&=\frac{o_p(1)}{\ED{\alpha_\star}+o_p(1)}=o_p(1),\\
A_2&=-\Rat{\mu_\star}{\alpha_\star}\cdot\frac{o_p(1)}{\ED{\alpha_\star}+o_p(1)}\\
&=o_p(1).
\end{align*} Therefore, since there are finitely many groups and folds, $\hat\tau\xrightarrow{p}\tau_0$.
\end{proof}

\begin{lemma}[Bias bound]\label{lem:bias-bound}
Suppose Assumptions~\ref{ass:consistency}--\ref{ass:biasrate} hold. Then
\begin{equation}\label{eq:holder-product-bound}
\left|\mathbb E[\psi(W,\hat\mu_\ell,\hat\alpha_\ell,\tau_0)]\right|
\leq O_p(1)\,
\|\hat\mu_\ell-\mu_0\|_{q/2}
\prod_{j=1}^C\|\hat\alpha_\ell^{(j)}-\alpha_0^{(j)}\|_{q_j/2}.
\end{equation}
\end{lemma}

\begin{proof}[Proof of Lemma~\ref{lem:bias-bound}]
First we will show that for any $\mu$ and $\alpha$ such that $\|\mu\|_q$ and every $\|\alpha^{(j)}\|_{q_j}$ are finite and the denominators in \eqref{eq:score} are positive,
\begin{equation}\label{eq:deterministic-bound}
\begin{aligned}
\left|\mathbb E[\psi(W,\mu,\alpha,\tau_0)]\right|
\leq{}&c_C\Bigg(1+\left[1+\max_{1\leq j\leq C}\big(\|\alpha^{(j)}\|_{q_j/2}+\|\alpha_0^{(j)}\|_{q_j/2}\big)\right]^C\\
&\qquad\times\bigg(p_0(\mathbf 0_C)\min_{S\subseteq\{1,\ldots,C\}}\bigg\{\mathbb E\left[\prod_{j\in S}\alpha_0^{(j)}(X)\,\middle|\,D=\mathbf 0_C\right]\\
&\qquad\qquad\qquad\times\ED{\alpha}\bigg\}\bigg)^{-1}\Bigg)^{C+1}\\
&\times\|\mu_0-\mu\|_{q/2}\prod_{j=1}^C\|\alpha_0^{(j)}-\alpha^{(j)}\|_{q_j/2},
\end{aligned}
\end{equation}
where $c_C$ only depends on $C$. For $t\in[0,1]^C$, let
\begin{align*}
F(t)&=\mathbb E\left[\{\mu_0(X)-\mu(X)\}\prod_{j=1}^C\Interp\,\middle|\,D=\mathbf 0_C\right],\\
G(t)&=\mathbb E\left[\prod_{j=1}^C\Interp\,\middle|\,D=\mathbf 0_C\right].
\end{align*}
For every $S\subseteq\{1,\ldots,C\}$,
\[
\frac{F(t)}{G(t)}\bigg|_{t_j=\mathbf 1\{j\in S\}\text{ for all }j}=\Ratz,
\]
which is the ratio for $S$ in \eqref{eq:population-bias}. So we will write the bias as an integral of a derivative of $F/G$, and then bound the derivative.

First we will show that $G$ is bounded away from zero. Each factor of the product in $G$ is $(1-t_j)\alpha^{(j)}+t_j\alpha_0^{(j)}$, so expanding the product and using \eqref{eq:density-identity}, we have that
\begin{align*}
G(t)
&=\sum_{S\subseteq\{1,\ldots,C\}}\Bigg\{\underbrace{\prod_{j\in S}t_j\prod_{j\notin S}(1-t_j)}_{\text{nonnegative, sum to one over }S}\;
\frac{1}{\underbrace{p_0(d^S)}_{\leq1}}\\
&\qquad\qquad\times\mathbb E\left[\prod_{j\in S}\alpha_0^{(j)}(X)\,\middle|\,D=\mathbf 0_C\right]\ED{\alpha}\Bigg\}\\
&\geq\min_{S\subseteq\{1,\ldots,C\}}\bigg\{\mathbb E\left[\prod_{j\in S}\alpha_0^{(j)}(X)\,\middle|\,D=\mathbf 0_C\right]\ED{\alpha}\bigg\}>0.
\end{align*}
Since $F$ and $G$ are polynomials in $t$, $F/G$ is smooth on $[0,1]^C$, so applying the fundamental theorem of calculus in each coordinate gives
\[
\int_{[0,1]^C}\frac{\partial^C}{\partial t_1\cdots\partial t_C}\frac{F(t)}{G(t)}\,dt=\sum_{S\subseteq\{1,\ldots,C\}}(-1)^{C-|S|}\frac{F(t)}{G(t)}\bigg|_{t_j=\mathbf 1\{j\in S\}\text{ for all }j}.
\]
Thus, since $(-1)^{|S|+C}=(-1)^{C-|S|}$,
\begin{equation}\label{eq:bias-integral}
\mathbb E[\psi(W,\mu,\alpha,\tau_0)]
=-\int_{[0,1]^C}\frac{\partial^C}{\partial t_1\cdots\partial t_C}\frac{F(t)}{G(t)}\,dt.
\end{equation}

Next we will compute the derivative. Since $F$ and $G$ are linear in each $t_j$, for every $T\subseteq\{1,\ldots,C\}$,
\begin{align*}
&\frac{\partial^{|T|}F(t)}{\prod_{j\in T}\partial t_j}\\
&\quad=\mathbb E\Bigg[\{\mu_0(X)-\mu(X)\}\prod_{j\in T}\{\alpha_0^{(j)}(X)-\alpha^{(j)}(X)\}\\
&\qquad\qquad\times\prod_{j\notin T}\Interp\,\Bigg|\,D=\mathbf 0_C\Bigg],
\end{align*}
and the derivative of $G$ is the same, but without the $\mu_0-\mu$ factor. We claim that the mixed partial derivative of $F/G$ with respect to $t_j$ for $j\in T$ is a sum, with integer coefficients that only depend on $|T|$, of terms
\[
\frac{\partial^{|T_0|}F(t)}{\prod_{j\in T_0}\partial t_j}\prod_{k=1}^m\frac{\partial^{|T_k|}G(t)}{\prod_{j\in T_k}\partial t_j}\Bigg/G(t)^{m+1},
\]
where $T_0,T_1,\ldots,T_m$ are disjoint, $T_1,\ldots,T_m$ are nonempty, and $T_0\cup\cdots\cup T_m=T$. This is true by induction on $|T|$, since by the quotient rule, differentiating such a term with respect to $t_i$ for $i\notin T$ either adds $i$ to exactly one of the sets, or adds the new set $T_{m+1}=\{i\}$.

Finally, we will bound each term. For any functions $h_1,\ldots,h_r$ and exponents with $\sum_k1/s_k=1$, the generalized H\"older's inequality gives
\[
\mathbb E[|h_1\cdots h_r|\mid D=\mathbf 0_C]
\leq\frac{\mathbb E[|h_1\cdots h_r|]}{p_0(\mathbf 0_C)}
\leq\frac{\prod_k\|h_k\|_{s_k}}{p_0(\mathbf 0_C)}.
\]
Since $2/q+\sum_{j=1}^C2/q_j=1$, we then have that
\begin{align*}
\left|\frac{\partial^{|T_0|}F(t)}{\prod_{j\in T_0}\partial t_j}\right|
&\leq\frac{1}{p_0(\mathbf 0_C)}\,\|\mu_0-\mu\|_{q/2}\prod_{j\in T_0}\|\alpha_0^{(j)}-\alpha^{(j)}\|_{q_j/2}
\prod_{j\notin T_0}\big(\|\alpha^{(j)}\|_{q_j/2}+\|\alpha_0^{(j)}\|_{q_j/2}\big),\\
\left|\frac{\partial^{|T_k|}G(t)}{\prod_{j\in T_k}\partial t_j}\right|
&\leq\frac{1}{p_0(\mathbf 0_C)}\prod_{j\in T_k}\|\alpha_0^{(j)}-\alpha^{(j)}\|_{q_j/2}
\prod_{j\notin T_k}\big(\|\alpha^{(j)}\|_{q_j/2}+\|\alpha_0^{(j)}\|_{q_j/2}\big),
\end{align*}
where in the second line the exponent $q/2$ is assigned to the constant function one. With $T=\{1,\ldots,C\}$, every $j$ is in exactly one of $T_0,\ldots,T_m$. So multiplying these bounds and using the lower bound on $G$, each term is bounded in absolute value by
\begin{align*}
&\left[1+\max_{1\leq j\leq C}\big(\|\alpha^{(j)}\|_{q_j/2}+\|\alpha_0^{(j)}\|_{q_j/2}\big)\right]^{C(m+1)}\\
&\quad\times\bigg(p_0(\mathbf 0_C)\min_{S}\bigg\{\mathbb E\left[\prod_{j\in S}\alpha_0^{(j)}(X)\,\middle|\,D=\mathbf 0_C\right]\ED{\alpha}\bigg\}\bigg)^{-(m+1)}\\
&\quad\times\|\mu_0-\mu\|_{q/2}\prod_{j=1}^C\|\alpha_0^{(j)}-\alpha^{(j)}\|_{q_j/2}.
\end{align*}
Therefore, since $m\leq C$, substituting into \eqref{eq:bias-integral} gives \eqref{eq:deterministic-bound}.

Finally, we will show \eqref{eq:holder-product-bound}. Fix $\ell$ and condition on the training sample for fold $\ell$. By Assumption~\ref{ass:firststage}(i), $\|\hat\mu_\ell\|_q\leq\|\mu_\star\|_q+\|\hat\mu_\ell-\mu_\star\|_q<\infty$ with probability approaching one. By Lemma~\ref{lem:convergence}, $\|\hat\alpha_\ell^{(j)}\|_{q_j}=O_p(1)$ for every $j$, and by \eqref{eq:normalizer-convergence} and \eqref{eq:positive-normalizers}, every denominator in \eqref{eq:score} at $\hat\alpha_\ell$ converges in probability to a positive limit. So with probability approaching one, \eqref{eq:deterministic-bound} holds with $\mu=\hat\mu_\ell$ and $\alpha=\hat\alpha_\ell$, and it remains to show that the factor raised to the power $C+1$ in \eqref{eq:deterministic-bound} is $O_p(1)$. Since $q_j/2\leq q_j$, $\|\hat\alpha_\ell^{(j)}\|_{q_j/2}\leq\|\hat\alpha_\ell^{(j)}\|_{q_j}=O_p(1)$, and $\|\alpha_0^{(j)}\|_{q_j/2}<\infty$ by Assumption~\ref{ass:biasrate}. Together with the positive limits of the denominators, this means that the factor is $O_p(1)$, which gives \eqref{eq:holder-product-bound}.
\end{proof}

\begin{proof}[Proof of Theorem~\ref{thm:asymp}]
The asymptotic variance is
\begin{equation}\label{eq:variance}
\begin{aligned}
\sigma^2:=\sum_{S\subseteq\{1,\ldots,C\}}
&\frac{1}{\ED{\alpha_\star}^2}\,
\mathbb E\Bigg[\mathbf 1\{D=d^S\}\prod_{j\notin S}\alpha_\star^{(j)}(X)^2\\
&\times\left\{Y-\mu_\star(X)-\Rat{\mu_\star}{\alpha_\star}\right\}^2\Bigg].
\end{aligned}
\end{equation}
First we will write $\sqrt n(\hat\tau-\tau_0)$ as a sum of four terms. By \eqref{eq:score},
\[
\sum_{S\subseteq\{1,\ldots,C\}}(-1)^{|S|+C}\Rat{\hat\mu_\ell}{\hat\alpha_\ell}=\tau_0-\mathbb E[\psi(W,\hat\mu_\ell,\hat\alpha_\ell,\tau_0)].
\]
Also, for each $\ell$ and $S$,
\begin{align*}
&\FRat\\
&\quad-\Rat{\hat\mu_\ell}{\hat\alpha_\ell}\\
&=\left\{\frac1{n_\ell}\SD\right\}^{-1}\frac1{n_\ell}\sum_{i\in I_\ell}\mathbf 1\{D_i=d^S\}\prod_{j\notin S}\hat\alpha_\ell^{(j)}(X_i)\\
&\qquad\times\left\{Y_i-\hat\mu_\ell(X_i)-\Rat{\hat\mu_\ell}{\hat\alpha_\ell}\right\}.
\end{align*}
Subtracting $\tau_0$ from \eqref{eq:estimator}, and adding and subtracting the corresponding terms at the limits, we then have that
\begin{equation}\label{eq:asymptotic-decomposition}
\sqrt n(\hat\tau-\tau_0)=A_1+A_2+A_3+A_4,
\end{equation}
where
\begin{align*}
A_1={}&\frac1{\sqrt n}\sum_{i=1}^n\sum_{S\subseteq\{1,\ldots,C\}}\frac{(-1)^{|S|+C}}{\ED{\alpha_\star}}\\
&\times\mathbf 1\{D_i=d^S\}\prod_{j\notin S}\alpha_\star^{(j)}(X_i)\\
&\times\left\{Y_i-\mu_\star(X_i)-\Rat{\mu_\star}{\alpha_\star}\right\},\\[6pt]
A_2={}&\frac1{\sqrt n}\sum_{\ell=1}^L\sum_{i\in I_\ell}\sum_{S\subseteq\{1,\ldots,C\}}\frac{(-1)^{|S|+C}}{\ED{\alpha_\star}}\\
&\times\Bigg[\mathbf 1\{D_i=d^S\}\prod_{j\notin S}\hat\alpha_\ell^{(j)}(X_i)\\
&\qquad\quad\times\left\{Y_i-\hat\mu_\ell(X_i)-\Rat{\hat\mu_\ell}{\hat\alpha_\ell}\right\}\\
&\qquad-\mathbf 1\{D_i=d^S\}\prod_{j\notin S}\alpha_\star^{(j)}(X_i)\\
&\qquad\quad\times\left\{Y_i-\mu_\star(X_i)-\Rat{\mu_\star}{\alpha_\star}\right\}\Bigg],\\[6pt]
A_3={}&\frac1{\sqrt n}\sum_{\ell=1}^L\sum_{i\in I_\ell}\sum_{S\subseteq\{1,\ldots,C\}}(-1)^{|S|+C}\\
&\times\left[\left\{\frac1{n_\ell}\SD\right\}^{-1}-\frac{1}{\ED{\alpha_\star}}\right]\\
&\times\mathbf 1\{D_i=d^S\}\prod_{j\notin S}\hat\alpha_\ell^{(j)}(X_i)\\
&\times\left\{Y_i-\hat\mu_\ell(X_i)-\Rat{\hat\mu_\ell}{\hat\alpha_\ell}\right\},\\[6pt]
A_4={}&-\sum_{\ell=1}^L\frac{n_\ell}{\sqrt n}\mathbb E[\psi(W,\hat\mu_\ell,\hat\alpha_\ell,\tau_0)].
\end{align*}
$A_1$ is the leading term, $A_2$ comes from estimating the nuisance functions, $A_3$ comes from estimating the denominators, and $A_4$ is the bias. We will show that $A_2$, $A_3$, and $A_4$ are $o_p(1)$, and that $A_1\xrightarrow{d}N(0,\sigma^2)$.

We will show that $A_4=o_p(1)$. By \eqref{eq:holder-product-bound} and \eqref{eq:productrate},
\[
|A_4|
\leq\max_{1\leq\ell\leq L}O_p(1)\,\sqrt n\,\|\hat\mu_\ell-\mu_0\|_{q/2}\prod_{j=1}^C\|\hat\alpha_\ell^{(j)}-\alpha_0^{(j)}\|_{q_j/2}=o_p(1).
\]

Next we will show that $A_2=o_p(1)$. Fix $\ell$ and $S$. The term in brackets in $A_2$, evaluated at a new observation $W$, is $B_1+B_2+B_3$, where
\begin{align*}
B_1={}&\mathbf 1\{D=d^S\}\{Y-\hat\mu_\ell(X)\}\prod_{j\notin S}\hat\alpha_\ell^{(j)}(X)\\
&-\mathbf 1\{D=d^S\}\{Y-\mu_\star(X)\}\prod_{j\notin S}\alpha_\star^{(j)}(X),\\[4pt]
B_2={}&-\Rat{\hat\mu_\ell}{\hat\alpha_\ell}\\
&\times\WDiff,\\[4pt]
B_3={}&-\left\{\Rat{\hat\mu_\ell}{\hat\alpha_\ell}\right.\\
&\qquad\left.-\Rat{\mu_\star}{\alpha_\star}\right\}\\
&\times\mathbf 1\{D=d^S\}\prod_{j\notin S}\alpha_\star^{(j)}(X).
\end{align*}
By \eqref{eq:normalizer-convergence} and \eqref{eq:positive-normalizers},
\begin{align*}
&\Rat{\hat\mu_\ell}{\hat\alpha_\ell}\\
&\qquad-\Rat{\mu_\star}{\alpha_\star}=o_p(1).
\end{align*}
So by \eqref{eq:score-convergence} and \eqref{eq:weight-convergence},
\[
\|B_1\|_2=o_p(1),
\qquad
\|B_2\|_2\leq O_p(1)\cdot o_p(1),
\qquad
\|B_3\|_2\leq o_p(1)\cdot\underbrace{\left\|\mathbf 1\{D=d^S\}\prod_{j\notin S}\alpha_\star^{(j)}\right\|_2}_{<\infty},
\]
and thus the term in brackets has $L^2$ norm $o_p(1)$. It also has mean zero, because for any $\mu$ and $\alpha$,
\begin{align*}
&\mathbb E\left[\Cw{\mu}{\alpha}{\Rat{\mu}{\alpha}}\right]\\
&\qquad=\EN{\mu}{\alpha}\\
&\qquad\quad-\Rat{\mu}{\alpha}\ED{\alpha}\\
&\qquad=0.
\end{align*}
Conditional on $\Cond$, the terms in brackets for $i\in I_\ell$ are i.i.d.\ with mean zero, so
\begin{align*}
&\mathbb E\Bigg[\Bigg(\frac1{\sqrt n}\sum_{i\in I_\ell}\Bigg[\mathbf 1\{D_i=d^S\}\prod_{j\notin S}\hat\alpha_\ell^{(j)}(X_i)\\
&\qquad\qquad\times\left\{Y_i-\hat\mu_\ell(X_i)-\Rat{\hat\mu_\ell}{\hat\alpha_\ell}\right\}\\
&\qquad\quad-\mathbf 1\{D_i=d^S\}\prod_{j\notin S}\alpha_\star^{(j)}(X_i)\\
&\qquad\qquad\times\left\{Y_i-\mu_\star(X_i)-\Rat{\mu_\star}{\alpha_\star}\right\}\Bigg]\Bigg)^2\\
&\qquad\qquad\qquad\Bigg|\,\Cond\Bigg]\\
&\quad=\frac{n_\ell}{n}\Bigg\|\mathbf 1\{D=d^S\}\prod_{j\notin S}\hat\alpha_\ell^{(j)}(X)\\
&\qquad\qquad\times\left\{Y-\hat\mu_\ell(X)-\Rat{\hat\mu_\ell}{\hat\alpha_\ell}\right\}\\
&\qquad\quad-\mathbf 1\{D=d^S\}\prod_{j\notin S}\alpha_\star^{(j)}(X)\\
&\qquad\qquad\times\left\{Y-\mu_\star(X)-\Rat{\mu_\star}{\alpha_\star}\right\}\Bigg\|_2^2\\
&\quad=o_p(1).
\end{align*}
By conditional Chebyshev's inequality and dominated convergence, as in the proof of Lemma~\ref{lem:convergence}, $n^{-1/2}$ times their sum is $o_p(1)$. Therefore, since there are finitely many groups and folds, $A_2=o_p(1)$.

Next we will show that $A_3=o_p(1)$. Fix $\ell$ and $S$. The term for $\ell$ and $S$ in $A_3$ is
\begin{align*}
&(-1)^{|S|+C}\underbrace{\left[\left\{\frac1{n_\ell}\SD\right\}^{-1}-\frac{1}{\ED{\alpha_\star}}\right]}_{o_p(1)\text{ by \eqref{eq:fold-averages} and \eqref{eq:positive-normalizers}}}\\
&\times\frac1{\sqrt n}\sum_{i\in I_\ell}\mathbf 1\{D_i=d^S\}\prod_{j\notin S}\hat\alpha_\ell^{(j)}(X_i)\\
&\qquad\times\left\{Y_i-\hat\mu_\ell(X_i)-\Rat{\hat\mu_\ell}{\hat\alpha_\ell}\right\}.
\end{align*}
By the argument for $A_2$,
\begin{align*}
&\frac1{\sqrt n}\sum_{i\in I_\ell}\mathbf 1\{D_i=d^S\}\prod_{j\notin S}\hat\alpha_\ell^{(j)}(X_i)\\
&\qquad\times\left\{Y_i-\hat\mu_\ell(X_i)-\Rat{\hat\mu_\ell}{\hat\alpha_\ell}\right\}\\
&\quad=\frac1{\sqrt n}\sum_{i\in I_\ell}\mathbf 1\{D_i=d^S\}\prod_{j\notin S}\alpha_\star^{(j)}(X_i)\\
&\qquad\times\left\{Y_i-\mu_\star(X_i)-\Rat{\mu_\star}{\alpha_\star}\right\}+o_p(1),
\end{align*}
and the summands on the right are i.i.d.\ with mean zero and, by the generalized H\"older's inequality, finite variance, so the right-hand side is $O_p(1)$ by the central limit theorem. Thus, the term for $\ell$ and $S$ is $o_p(1)\cdot O_p(1)=o_p(1)$, and therefore $A_3=o_p(1)$.

Now we will show that $A_1\xrightarrow{d}N(0,\sigma^2)$. The summands of $A_1$ are i.i.d., and they have mean zero by the argument for $A_2$. Since $\mathbf 1\{D=d^S\}\mathbf 1\{D=d^{S'}\}=0$ for $S\ne S'$, the cross terms vanish, so the variance of each summand is
\begin{align*}
&\mathbb E\Bigg[\Bigg(\sum_{S\subseteq\{1,\ldots,C\}}\frac{(-1)^{|S|+C}}{\ED{\alpha_\star}}\\
&\qquad\times\mathbf 1\{D=d^S\}\prod_{j\notin S}\alpha_\star^{(j)}(X)\\
&\qquad\times\left\{Y-\mu_\star(X)-\Rat{\mu_\star}{\alpha_\star}\right\}\Bigg)^2\Bigg]\\
&\quad=\sum_{S\subseteq\{1,\ldots,C\}}\frac{1}{\ED{\alpha_\star}^2}\\
&\qquad\times\mathbb E\Bigg[\Bigg(\mathbf 1\{D=d^S\}\prod_{j\notin S}\alpha_\star^{(j)}(X)\\
&\qquad\qquad\times\left\{Y-\mu_\star(X)-\Rat{\mu_\star}{\alpha_\star}\right\}\Bigg)^2\Bigg],
\end{align*}
which is $\sigma^2$ in \eqref{eq:variance}. By the central limit theorem, $A_1\xrightarrow{d}N(0,\sigma^2)$. Therefore, substituting back into \eqref{eq:asymptotic-decomposition} and applying Slutsky's theorem, $\sqrt n(\hat\tau-\tau_0)\xrightarrow{d}N(0,\sigma^2)$.

Finally, we will show that $\hat\sigma\xrightarrow{p}\sigma$. By \eqref{eq:variance-estimator}, $\hat\sigma^2$ is the sum over $\ell$ and $S$ of $n_\ell/n$ times
\begin{align*}
&\left\{\frac1{n_\ell}\SD\right\}^{-2}\frac1{n_\ell}\sum_{i\in I_\ell}\mathbf 1\{D_i=d^S\}\prod_{j\notin S}\hat\alpha_\ell^{(j)}(X_i)^2\\
&\qquad\times\left\{Y_i-\hat\mu_\ell(X_i)-\FRat\right\}^2.
\end{align*}
By \eqref{eq:fold-averages} and \eqref{eq:positive-normalizers},
\[
\left\{\frac1{n_\ell}\SD\right\}^{-2}\xrightarrow{p}\frac{1}{\ED{\alpha_\star}^2}.
\] It remains to show that the average converges in probability to the expectation in the term for $S$ in \eqref{eq:variance}. We have that the average minus this expectation is $C_1+C_2$, where
\begin{align*}
C_1={}&\frac1{n_\ell}\sum_{i\in I_\ell}\Bigg[\mathbf 1\{D_i=d^S\}\prod_{j\notin S}\hat\alpha_\ell^{(j)}(X_i)^2\\
&\qquad\quad\times\left\{Y_i-\hat\mu_\ell(X_i)-\FRat\right\}^2\\
&\qquad-\mathbf 1\{D_i=d^S\}\prod_{j\notin S}\alpha_\star^{(j)}(X_i)^2\\
&\qquad\quad\times\left\{Y_i-\mu_\star(X_i)-\Rat{\mu_\star}{\alpha_\star}\right\}^2\Bigg],\\[6pt]
C_2={}&\frac1{n_\ell}\sum_{i\in I_\ell}\mathbf 1\{D_i=d^S\}\prod_{j\notin S}\alpha_\star^{(j)}(X_i)^2\\
&\qquad\times\left\{Y_i-\mu_\star(X_i)-\Rat{\mu_\star}{\alpha_\star}\right\}^2\\
&-\mathbb E\Bigg[\mathbf 1\{D=d^S\}\prod_{j\notin S}\alpha_\star^{(j)}(X)^2\\
&\qquad\times\left\{Y-\mu_\star(X)-\Rat{\mu_\star}{\alpha_\star}\right\}^2\Bigg].
\end{align*}
By the law of large numbers, $C_2=o_p(1)$. For $C_1$, factoring each difference of squares and applying Cauchy--Schwarz gives
\begin{align*}
|C_1|\leq{}&\Bigg\{\frac1{n_\ell}\sum_{i\in I_\ell}\Bigg[\mathbf 1\{D_i=d^S\}\prod_{j\notin S}\hat\alpha_\ell^{(j)}(X_i)\\
&\qquad\qquad\times\left\{Y_i-\hat\mu_\ell(X_i)-\FRat\right\}\\
&\qquad\quad-\mathbf 1\{D_i=d^S\}\prod_{j\notin S}\alpha_\star^{(j)}(X_i)\\
&\qquad\qquad\times\left\{Y_i-\mu_\star(X_i)-\Rat{\mu_\star}{\alpha_\star}\right\}\Bigg]^2\Bigg\}^{1/2}\\
&\times\Bigg\{\frac1{n_\ell}\sum_{i\in I_\ell}\Bigg[\mathbf 1\{D_i=d^S\}\prod_{j\notin S}\hat\alpha_\ell^{(j)}(X_i)\\
&\qquad\qquad\times\left\{Y_i-\hat\mu_\ell(X_i)-\FRat\right\}\\
&\qquad\quad+\mathbf 1\{D_i=d^S\}\prod_{j\notin S}\alpha_\star^{(j)}(X_i)\\
&\qquad\qquad\times\left\{Y_i-\mu_\star(X_i)-\Rat{\mu_\star}{\alpha_\star}\right\}\Bigg]^2\Bigg\}^{1/2}.
\end{align*}
The term in the first brackets is $B_1+B_2+B_3$ evaluated at $W_i$, with the fold ratio in place of the ratio at $(\hat\mu_\ell,\hat\alpha_\ell)$. So by the triangle inequality, the first factor is at most
\begin{align*}
&\Bigg\{\frac1{n_\ell}\sum_{i\in I_\ell}\mathbf 1\{D_i=d^S\}\Big[\DiffiA-\DiffiB\Big]^2\Bigg\}^{1/2}\\
&+\left|\FRat\right|\\
&\qquad\times\Bigg\{\frac1{n_\ell}\sum_{i\in I_\ell}\left(\WDiffi\right)^2\Bigg\}^{1/2}\\
&+\Bigg|\FRat\\
&\qquad-\Rat{\mu_\star}{\alpha_\star}\Bigg|\\
&\qquad\times\Bigg\{\frac1{n_\ell}\sum_{i\in I_\ell}\mathbf 1\{D_i=d^S\}\prod_{j\notin S}\alpha_\star^{(j)}(X_i)^2\Bigg\}^{1/2}.
\end{align*}
By \eqref{eq:empirical-score-convergence}, \eqref{eq:fold-averages}, \eqref{eq:positive-normalizers}, and the law of large numbers, this is
\[
\underbrace{o_p(1)}_{\text{first line}}+\underbrace{O_p(1)\cdot o_p(1)}_{\text{second and third lines}}+\underbrace{o_p(1)\cdot O_p(1)}_{\text{last three lines}}=o_p(1).
\]
By the triangle inequality and the law of large numbers, the second factor in the bound on $|C_1|$ is $O_p(1)$, so $|C_1|\leq o_p(1)\cdot O_p(1)=o_p(1)$. Therefore, since $\sum_\ell n_\ell/n=1$ and there are finitely many groups and folds, the continuous mapping theorem gives $\hat\sigma^2\xrightarrow{p}\sigma^2$, and thus $\hat\sigma\xrightarrow{p}\sigma$. If $\sigma^2>0$, Slutsky's theorem then gives $\sqrt n(\hat\tau-\tau_0)/\hat\sigma\xrightarrow{d}N(0,1)$.
\end{proof}

\end{document}